\RequirePackage[T1]{fontenc}
\documentclass[10pt,journal]{IEEEtran}
\usepackage{amsmath,amssymb,mathtools,booktabs}
\usepackage{tikz}
\usetikzlibrary{arrows.meta}
\usepackage[hidelinks,bookmarksnumbered,bookmarksopen,bookmarksopenlevel=1]{hyperref}
\usepackage[figure,figure*]{hypcap}
\hypersetup{pdftitle={Ordered Templates for Recovering Pairs and the AND-OR Interference Channel},
pdfauthor={Zhiheng Sha}}
\newtheorem{theorem}{Theorem}[section]
\newtheorem{lemma}[theorem]{Lemma}
\newtheorem{proposition}[theorem]{Proposition}
\newtheorem{corollary}[theorem]{Corollary}
\newtheorem{example}[theorem]{Example}

\newcommand{\A}{\mathcal A}
\newcommand{\B}{\mathcal B}
\newcommand{\X}{\mathcal X}
\newcommand{\Y}{\mathcal Y}
\newcommand{\E}{\mathbb E}
\newcommand{\Prob}{\mathbb P}
\newcommand{\ind}{\mathbf{1}}
\newcommand{\given}{\,\vert\,}
\newcommand{\Out}{\mathcal L}
\newcommand{\Tem}{\mathcal T}
\newcommand{\Env}{\mathcal E}
\newcommand{\Read}{\mathcal R}
\newcommand{\Law}{\mathcal P}
\newcommand{\code}[1]{\nolinkurl{#1}}
\newcommand{\floor}[1]{\lfloor #1\rfloor}
\newcommand{\ceil}[1]{\lceil #1\rceil}

\allowdisplaybreaks[2]
\title{Ordered Templates for Recovering Pairs\\and the AND--OR Interference Channel}
\author{Zhiheng Sha\thanks{The author is with Northeast Normal University, Changchun 130024, China (e-mail: \mbox{zhihengsha@nenu.edu.cn}).}}
\begin{document}
\maketitle
\begin{abstract}
On the binary AND--OR interference channel without feedback,
one receiver sees the bitwise AND of the two input words and
the other their bitwise OR. Each must decode its own message
from its output alone for every message pair. Disjoint
coordinate allocations achieve one bit per use. We bound the
zero-error sum capacity by $1.056547896037$ bits per use.
Equivalently, for a recovering pair on $n>0$ points, the product
of the family sizes is at most $2^{1.056547896037n}$ and hence
strictly less than $(2.07995)^n$. Simonyi's sandglass conjecture
predicts a base of two. Our capacity bound falls below the zero-error
sum rate $(\log_2 9)/3$ achievable in three uses when each
receiver also knows the other sender's input.
Both couplings in the proof read one word forward and the
other backward. First we couple the marginal laws of the two
set differences and form new differences from the sets they
identify. Given either coupled difference, its replacement
can reveal information about the other. Single-bit lower
bounds on this conditional mutual information reduce the
description cost. Second, two words from one family serve as
templates for drawing two from the other. Preserving the
relative order of positions missed by both lets us compare
conditional entropy increments across steps. At stationarity,
expected changes in convex potentials cancel, yielding a
projection inequality for arbitrary independent inputs on
cancellative pairs. We combine both estimates at common
membership probabilities and verify a finite certificate by
integer and rational arithmetic.
\end{abstract}
\begin{IEEEkeywords}
Entropy inequalities, interference channels, recovering pairs, zero-error capacity.
\end{IEEEkeywords}

\section{Introduction}\label{sec:intro}
Giving a binary coordinate to just one of two senders guarantees
one bit of communication over the AND--OR interference channel.
Can the senders do better by using the same coordinates if neither
receiver can tolerate a single decoding error?

At each use of the channel, receiver 1 observes the AND of the
two input bits and receiver 2 observes their OR.\footnote{We use the receiver order of Nair
and Yazdanpanah \cite[Sec.~II]{NY}. Levi et al.\
\cite[arXiv v2, Sec.~III-A]{LVLE} put the OR receiver first.}
Sender $j$ maps each of its $M_j\ge1$ messages to a fixed binary
word of length $n$, without feedback or knowledge of the other
message. For \emph{every} message pair, receiver $j$ must recover
message $j$ from its output word alone. On coordinates assigned to
sender 1, sender 2 transmits ones. On the remaining coordinates,
sender 1 transmits zeros. The assigned sender can use all binary
strings on its coordinates, so $M_1M_2=2^n$.

With vanishing average error, Nair and Yazdanpanah
\cite[Prop.~1]{NY} achieved a sum rate above $1.015$ bits per use.
The zero-error question has a combinatorial formulation. A single
zero-error code of positive length with $M_1M_2>2^n$ would disprove
Simonyi's sandglass conjecture on the Boolean lattice
\cite[pp.~389--390]{AS}. Our bound holds at every block length.

\subsection{Recovering pairs and zero-error codes}
For $[n]=\{1,\ldots,n\}$, a \emph{recovering pair} consists of
families $\A,\B\subseteq 2^{[n]}$ such that
\begin{equation}\label{eq:original}
\begin{aligned}
 a\cup b=a'\cup b'&\ \Longrightarrow\ a=a',\\
 a\cap b=a'\cap b'&\ \Longrightarrow\ b=b'
\end{aligned}
\end{equation}
for every $(a,b),(a',b')\in\A\times\B$. The conjecture asserts that
$|\A||\B|\le 2^n$. All complements are in $[n]$ and all logarithms
are to base two unless written $\ln$.

\begin{theorem}\leavevmode\phantomsection\label{thm:main}%
For any recovering pair on $[n]$ with $n\ge 0$,
\begin{equation}\label{eq:bound}
 |\A||\B|\le 2^{\rho n},\qquad
 \rho=\frac{1056547896037}{10^{12}}.
\end{equation}
For $n>0$ we have $2^{\rho n}<(2.07995)^n$.
\end{theorem}

For nonempty families, use the code correspondence of
\cite[Sec.~I-A]{NY}. Identify each set with its indicator word. Sending $a^c,b^c$ gives
output supports $(a\cup b)^c,(a\cap b)^c$, respectively, so
\eqref{eq:original} gives the two decoders. Conversely, fixing
the other message shows that each zero-error encoder is injective.
The complements of the two codebooks therefore satisfy
\eqref{eq:original} with family sizes $M_1,M_2$. Thus the conjecture holds for all $n$ if
and only if the zero-error sum capacity equals one bit per use.

\begin{corollary}\leavevmode\phantomsection\label{cor:capacity}%
The zero-error sum capacity of the AND--OR interference channel
without feedback, measured in bits per channel use, satisfies
\begin{equation}\label{eq:capacity}
 1\le C_{\mathrm{sum},0}\le \rho=1.056547896037 .
\end{equation}
\end{corollary}
\begin{IEEEproof}
Take the supremum of $n^{-1}\log(M_1M_2)$ over all such codes
and all $n>0$. This also gives the asymptotic capacity. Repeat any
fixed code on consecutive blocks and pad the last partial block
with fixed inputs. The loss in rate tends to zero.
By Theorem~\ref{thm:main}, every sum rate is at most $\rho$.
Coordinate allocation attains one bit per use.
\end{IEEEproof}
The upper bound still exceeds the rate constructed for vanishing
average error in \cite[Sec.~II-A]{NY}. Whether the two sum
capacities differ remains open.

\subsection{What a difference reveals}
Write $r=a^c$, $s=b$ and let $\X,\Y$ denote the resulting families.
The senders transmit $r,s^c$, respectively. The first output
and the complement of the second are the
\emph{difference readings}
\begin{equation}\label{eq:words}
 r\setminus s=(a\cup b)^c,\qquad s\setminus r=a\cap b .
\end{equation}
Since $a\mapsto r$ is bijective, \eqref{eq:original} says exactly
that the first difference determines $r$ and the second determines
$s$ throughout $\X\times\Y$. Call the set determined by a reading
its owner and the other set its partner. A zero in the reading may
hide a one in the owner. Once the receiver has decoded the whole
word, it knows which ones its partner erased.

For a fixed $s$, the bits of $r$ outside $s$ must distinguish all
words of $\X$. The analogous projection onto the complement of any
fixed $r$ must be injective on $\Y$. These two requirements define
a \emph{cancellative pair}. In this decoding problem each receiver
is given the other sender's input. For example, let $\X=\Y=\{\{1\},\{2\}\}$. Both projections
are injective for every fixed partner, yet either diagonal pair
gives two empty readings. Full recovery lets us change the partner
without telling the decoder.

On three coordinates, taking both families to consist of all
three singletons again gives a cancellative pair. Repeating
this construction on $m$ disjoint triples gives product $9^m$
\cite[p.~264]{HK}, \cite[p.~2, footnote~2]{MSV}.
For each triple the senders transmit $r$ and $s^c$, where
$r,s$ are the chosen singletons. If each receiver knows the
other input, the senders thus achieve $(\log 9)/3$ bits per use.
Since $2.07995^3<9$, Theorem~\ref{thm:main} rules out this
zero-error sum rate at every positive block length without that
knowledge.

\subsection{Prior bounds and the role of the input law}
Mond, Souza, and Versteegen \cite[Th.~1.2]{MSV} obtained the
exponential base $2.2543$ for recovering pairs. Fang and Huang
\cite[Th.~1.1]{FH} proved the sharp base $9/4$ for cancellative
pairs. See also Chang \cite{Chang} for a hypercontractive proof.
Costa \cite[Th.~1.1]{Costa} obtained $2.23949$ for recovering pairs
by combining entropy bounds and using cancellation on derived
families. Demin obtained $2.13$ by reading words in opposite orders
\cite[Th.~1]{D1}, then $2.1195$ and $2.11946$ by a finite
maximization \cite[Th.~1 and Cor.~9]{D2}. He also proved the
conjectured bound when the two average set sizes in $\X,\Y$ sum to
at most $17n/40$ \cite[Th.~1]{D3}.

Fang and Huang \cite[pp.~4, 7]{FH} weight pairs of words according
to their union size and scale the weights to preserve uniform
marginals. They also describe sampling from the intersection.
The author's earlier preprint \cite[Th.~1.1]{Transport} gives
the base $2.08964$ for recovering pairs. Theorem~\ref{thm:main}
lowers the corresponding rate bound from $1.0632538945493$ to
$1.056547896037$ bits per use. The proof is self-contained.

The transport argument bounds a conditional entropy increment
by the entropy of a single bit. By retaining the order of
exposure, we can instead compare increments of the same word
law at the same coordinate under different conditioning sets.

The earlier argument combines eighteen weighted laws. For the
first nine it marks positions at which both words are zero. For
the last nine it samples marks from the intersection and couples
two words from one family to minimize the weighted number of
positions they both miss, conditional on the marks. Exchanging
the two families cancels the two optimal transport values
\cite[Secs.~V--VII]{Transport}.

To bound the family sizes, we draw $r\in\X$ and $s\in\Y$
independently and uniformly. At each position the probability
of membership in $r\cap s$ is the product of the two membership
probabilities. The transmitted words are $r$ and $s^c$.
From \cite{Transport} we take the replacement codes and the use
of two templates from one family. In both constructions we use
Demin's coupling in opposite orders
\cite[Lemma~2]{D1}, \cite[Lemma~2]{D2}. These orders specify
how we expand the word laws in the proof. The senders still
choose their entire words before transmission.

\subsection{Two uses of a cut}\label{sec:overview}
The two differences from one transmission are disjoint.
We couple them anew, preserving their marginal laws but
allowing them to intersect. We pair their decoded owners
to form new readings. The replacement argument of
\cite[Sec.~VIII and App.~B]{Transport} reads both differences
in the same order. We read one forward and the other backward.
At each coordinate the prefix of the first reading and the
suffix of the second, both excluding the current bits, are
independent. Each history determines its own conditional probability of a one.
These probabilities are independent even though the current
bits may be dependent.

Given both histories \emph{and both current bits}, the unread
segments are conditionally independent. Yet the probability
that a zero hides a one can depend on the opposite history.
The scalar optimization of \cite[App.~B]{Transport} bounds
the replacement cost uniformly over both hidden probabilities.
In \eqref{eq:reading} we then take the supremum over all
finitely supported product laws for the two conditional
probabilities of a one, keeping only their means fixed.

In the second experiment two words from one family serve as
templates. Together with the order used to draw them, they
determine the order for coupling two words from the other family. Demin \cite[Sec.~2.1 and Prop.~6]{D2}
uses one word from each family as a template and compares a
function at a maximizing template with its value at a random
successor. He also mentions a stationary-distribution argument
for $2.1195$ \cite[p.~1]{D2}. For arbitrary input laws,
Demin \cite[Th.~10 and Cor.~11]{D2} bounds a weighted sum of
conditional output entropies and minimum mutual informations,
with an application to worst-case list sizes.

For arbitrary independent inputs on a cancellative pair,
Theorem~\ref{thm:templates} bounds the sum of two residual
entropies, one for each input given the other and their
intersection. The bound is a fixed fraction of the total input
entropy plus a sum of local prices.

As in \cite[Sec.~VII]{Transport}, both templates come from
the \emph{same} family. Our state also records the coordinate order used to draw them.
Positions missed by both retain their relative order at the
next step. This lets us compare conditional entropy increments
at the same coordinate across steps (Lemma~\ref{lem:aligned}).
In Example~\ref{ex:order}, changing the middle order from
$(2,1)$ to $(1,2)$ only in the next step makes bit~2
predictable and breaks the comparison.

\begin{figure*}[!t]
\centering
\begin{tikzpicture}[x=.01\textwidth,y=1em,
 box/.style={draw,align=center,line width=.5pt,inner xsep=2pt,
 inner ysep=3.5pt,font=\footnotesize,minimum height=3.6em},
 pathline/.style={line width=.55pt,-{Stealth[length=4.3pt,width=4pt]}},
 pair/.style={box,minimum width=.465\textwidth},
 band/.style={box,minimum width=.96\textwidth,fill=black!6,minimum height=2.7em}]
\node[band] (start) at (50,0)
 {\textbf{Independent inputs}\quad Split the total entropy by \eqref{eq:master}\\
 Use opposite reading orders in each experiment};
\node[pair] (read) at (25.25,-4.7)
 {\textbf{Difference readings}\quad Prop.~\ref{prop:reading}, Lemma~\ref{lem:nested}\\Decode the owners and pair them\\Bound the integrand in \eqref{eq:out} for all posteriors};
\node[pair] (order) at (74.75,-4.7)
 {\textbf{Ordered templates}\quad Theorem~\ref{thm:templates}\\Pass on the order of common misses\\Cancel the potentials to obtain \eqref{eq:template}};
\node[band] (price) at (50,-9.4)
 {\textbf{One coordinate}\quad Combine the two bounds at the same membership probabilities $(x,y)$ in \eqref{eq:criterion}};
\node[pair] (analytic) at (25.25,-14.1)
 {\textbf{Local criterion}\quad Theorem~\ref{thm:criterion}\\A uniform bound on the cost gives\\the same bound per channel use};
\node[pair] (test) at (74.75,-14.1)
 {\textbf{Finite test}\quad Proposition~\ref{prop:square}\\Round the biases and combine five polynomials\\using 16 controls per square};
\node[pair] (data) at (74.75,-19.15)
 {\textbf{Certificate}\quad Proposition~\ref{prop:certificate}\\Check the cover and all $6336$ control values\\to certify the uniform bound $\rho$};
\node[pair,fill=black!6] (final) at (25.25,-19.15)
 {\textbf{Theorem~\ref{thm:main}}\\Apply the criterion with constant $\rho$\\and compare $2^\rho$ with $2.07995$};
\foreach \name in {read,order}{
 \draw[pathline] (start.south -| \name.north) -- (\name.north);
 \draw[pathline] (\name.south) -- (price.north -| \name.south);
}
\foreach \name in {analytic,test}
 \draw[pathline] (price.south -| \name.north) -- (\name.north);
\draw[pathline] (test.south) -- (data.north);
\draw[pathline] (analytic.south) -- (final.north);
\draw[pathline] (data.west) -- (final.east);
\end{tikzpicture}
\caption{Draw independent uniform inputs from a recovering pair.
The two readings have means $x(1-y),y(1-x)$. The template bound
also holds for arbitrary independent laws on a cancellative pair.
Given the incoming state, both new bits have mean $x$ in an $X$
step and $y$ in a $Y$ step. Below the two estimates, the left
branch explains why a uniform bound suffices. The right branch
verifies it for $x\le y$. Transposing the local data covers $x>y$.}
\label{fig:map}
\end{figure*}
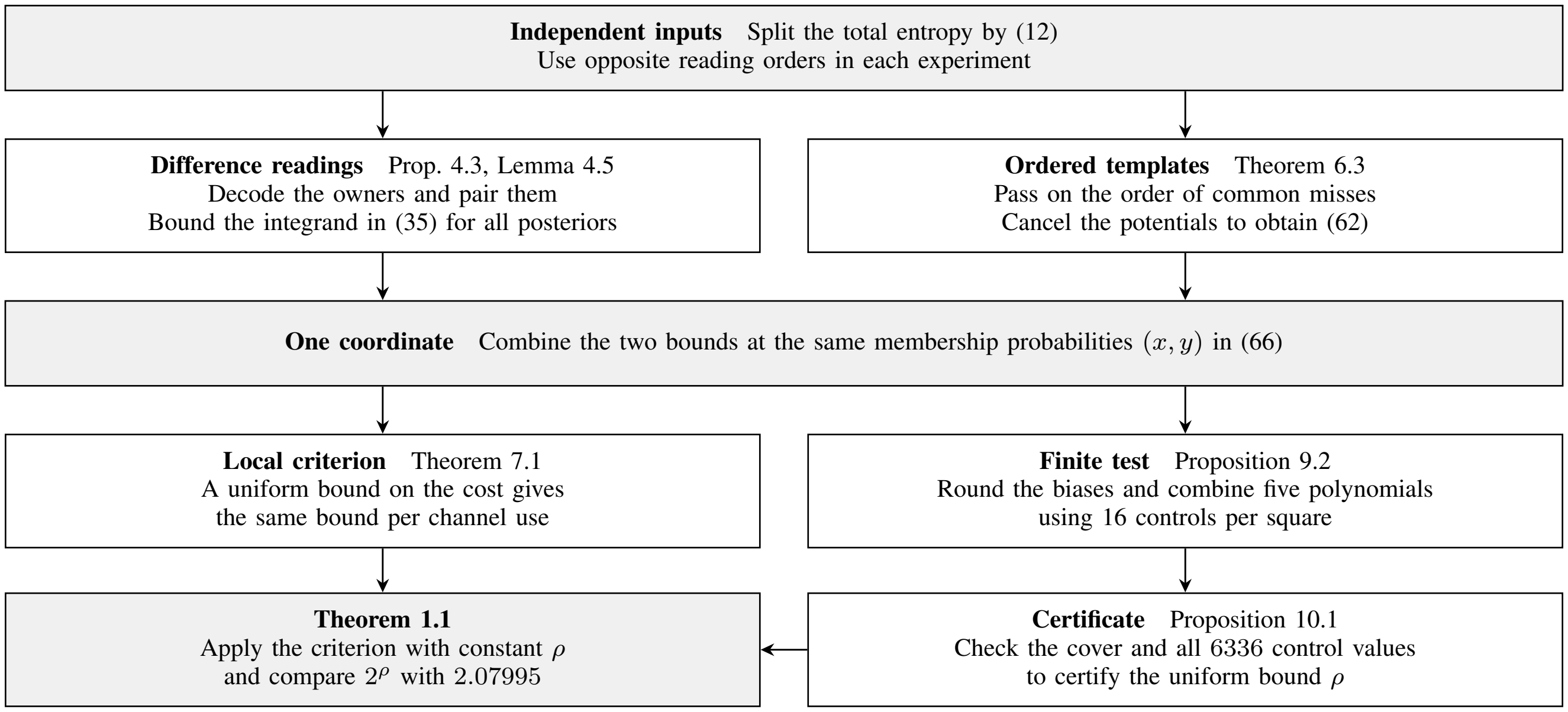

For each fixed template, the bits outside it determine the
whole word from the other family. Lemma~\ref{lem:transfer}
uses conditional expectations to transfer an entropy
deduction from positions outside one template to those
missed by both. Convex potentials account for dependence
across steps. Their expected changes cancel at stationarity.

The transport inequality \cite[Th.~7.2]{Transport} uses two
input laws on each family. When they coincide within each
family, a common breakpoint and shifts from the transport fixed
point recover that projection inequality. At the corner
that determines our certificate, we fix the weights, the eight
reading prices and the interpolated cost table. There our potentials give a strictly lower price
than any pair of one-breakpoint functions with the transport
slopes, even if their breakpoints differ. Section~\ref{sec:certificate}
specifies the comparison.

We add the two bounds before maximizing over the membership
probabilities. Costa \cite[eq.~(41) and Prop.~4.2]{Costa} likewise
uses common coordinate marginals, restricting them to those of
a minimal counterexample.
Our calculation covers the entire square $[0,1]^2$.
One estimate charges for changing an unknown partner. The other
controls how much uncertainty remains when the partner and the
intersection are known. Maximizing separately would let the two
estimates use incompatible input probabilities even within a small
square. We give an explicit instance of this loss in the finite
calculation. Fig.~\ref{fig:map} shows how that calculation enters
the proof.

\section{How to split the input entropy}\label{sec:inputs}
Theorem~\ref{thm:main} is immediate if a family is empty or $n=0$.
Assume henceforth that $n>0$ and both families are nonempty.
Under the original law $\Prob_0$ take $X,Y$ independently and
uniformly from $\X,\Y$. Bits of a word need not be independent.
We write $X_I$ for the bits in $I\subseteq[n]$. Define
\begin{equation}\label{eq:read}
 P=X\setminus Y,\quad W=Y\setminus X,\quad K=X\cap Y .
\end{equation}
The channel outputs are $P,W^c$. We call $X,Y$ the inputs of
the difference model. Their total entropy in bits is
\begin{equation}\label{eq:R}
 R=H(X,Y)=H(X)+H(Y)=\log(|\A||\B|).
\end{equation}
Write $[v]_+=\max(v,0)$. For $0\le a\le1$ the binary entropy is
\[
 h(a)=-a\log a-(1-a)\log(1-a),
\]
with $0\log 0=0$.

\subsection{Two descriptions of the missing information}
Each reading gives the entire intersection. Indeed, $P$ determines
$X$ and $W$ determines $Y$, so $K=X\setminus P=Y\setminus W$.
The uncertainty about the other word is
\begin{equation}\label{eq:private}
 s_X=H(X\given W),\qquad s_Y=H(Y\given P).
\end{equation}
We will use a projection identity related
to Costa's decomposition \cite[eq.~(15)]{Costa}. Define
\begin{equation}\label{eq:projections}
\begin{aligned}
 \Delta_X&=H(X\given Y,K)=H(X)-\E_{s\sim Y} H(X_s),\\
 \Delta_Y&=H(Y\given X,K)=H(Y)-\E_{r\sim X} H(Y_r).
\end{aligned}
\end{equation}
Here $s\sim Y$ means that $s$ is drawn from the law of $Y$.
For fixed $s$, $H(X_s)$ averages over the whole law of $X$.
Indeed, conditional on $Y=s$, the intersection records precisely
$X_s$, and independence leaves the law of $X$ unchanged. Thus
$H(X\given Y,K)=H(X\given Y)-H(K\given Y)$ gives the first line.
Conditioning on $X=r$ gives the second. Both identities hold for
arbitrary independent input laws.

Full recovery gives the additional equalities
\begin{equation}\label{eq:recover}
 s_X=R-H(W)=\Delta_X,\qquad
 s_Y=R-H(P)=\Delta_Y.
\end{equation}
Cancellation already gives $s_X=R-H(W)$ since $X,W$ determine
$Y$. As $(Y,W)$ and $(Y,K)$ determine each other, the chain rule gives
\[
 s_X-\Delta_X=H(Y\given W),\qquad
 s_Y-\Delta_Y=H(X\given P).
\]
Full recovery makes both gaps zero. In the two-singleton example
of Section~\ref{sec:intro}, independent uniform draws give
$\Delta_X=0$, since the intersection tells us whether the words
agree. But $W$ is empty half the time and then leaves two equally
likely choices of $X$, so $s_X=1/2$.

\subsection{Balancing the two estimates}
In an auxiliary description of $X$, we change its partner and
encode the resulting reading. The cost depends on the side
information in this description. With the old partner $Y$ we
have $H(X\given Y)$ bits to describe. With the old reading $W$
we have $s_X$ bits, since $W$ also reveals the intersection. We mix the two bounds with
weights $1-\mu$ and $\mu$, where $0\le\mu\le1$, and do the same
for $Y$. The quantity to be bounded is
\begin{equation}\label{eq:L}
\begin{aligned}
 \Out &=(1-\mu)\{H(X\given Y)+H(Y\given X)\}\\
      &\quad+\mu(s_X+s_Y)\\
      &=(1+\mu)R-\mu\{H(P)+H(W)\}.
\end{aligned}
\end{equation}
The template argument estimates the uncertainty in
\eqref{eq:projections} after subtracting a fraction $t_0\in[0,1]$
of each word entropy. For a recovering pair this gives
\begin{equation}\label{eq:T}
 \Tem=s_X+s_Y-t_0 R=(2-t_0)R-H(P)-H(W).
\end{equation}
Give this second estimate weight $\chi/2$, with $\chi\ge0$.
Each reading entropy now has coefficient $-\mu-\chi/2$. Move both to the
first term, where the chain rule can use the same histories as
the replacement codes. The result is
\begin{equation}\label{eq:master}
 DR=\big[\Out+\beta\{H(P)+H(W)\}\big]+\tfrac{\chi}{2}\Tem
\end{equation}
with $\beta=\mu+\chi/2$ and $D=1+\mu+\chi(1-t_0/2)$.
For the finite certificate we take
\begin{equation}\label{eq:weights}
\begin{gathered}
 \mu=\tfrac{27}{100},\qquad \chi=\tfrac72,\qquad
 t_0=\tfrac9{100},\\
 \beta=\tfrac{101}{50},\qquad D=\tfrac{369}{80}.
\end{gathered}
\end{equation}
The first three weights are common to all sites and determine
$\beta$ and $D$. The coefficient $\beta$ weights the two reading
entropies. The rate bound $\rho$ will follow from a uniform bound
on the weighted cost divided by $D$.

At coordinate $i$ let $x=\Prob_0(X_i=1)$, $y=\Prob_0(Y_i=1)$.
The transmitted words are $X,Y^c$, so the one-probabilities at
the two encoders are $x,1-y$. We often suppress $i$ in local
formulas. The one-probabilities
of $P_i,W_i,K_i$, respectively, are
\begin{equation}\label{eq:density}
 \bar p=x(1-y),\qquad \bar q=y(1-x),\qquad \kappa=xy .
\end{equation}
These three numbers suffice for the first estimate since
$x=\bar p+\kappa$ and $y=\bar q+\kappa$. The second uses
$x,y$ directly. The two reading means alone can lose information.
For example, $x=y=1/4$ and $x=y=3/4$ both give
$\bar p=\bar q=3/16$, yet $\kappa$ is $1/16$ or $9/16$.
Both cases occur in recovering pairs. Give each family four
words on five sites. Identify the words of $\X$ by distinct
two-bit labels at sites 2 and 3, and those of $\Y$ at sites 4
and 5. Put zeros at the other family's label sites. In each
family use a one at site 1 in one word for the first example
and in three for the second. Each reading retains the owner's
label. Table~\ref{tab:laws} distinguishes the laws used in
the two estimates.
\begin{table*}[!t]
\caption{Marginal laws in the two auxiliary experiments and their relation to the original inputs}
\label{tab:laws}
\centering
\renewcommand{\arraystretch}{1.16}
\begin{tabular}{@{}p{.195\textwidth}p{.331\textwidth}p{.413\textwidth}@{}}
\toprule
Experiment & Draw or operation & Distribution used in the bound\\
\midrule
Original inputs & Draw $X,Y$ independently & $(X,Y)$ has product law $\Prob_0$. Equation~\eqref{eq:read} gives $P,W,K$\\
Coupled readings & Apply Lemma~\ref{lem:cut} and decode both owners & $P$ keeps its law and $Q$ has the law of $W$. The strict histories are independent\\
Two completions & Draw an old partner for each reading & $(X,Y)$ and $(X',Y')$ each have law $\Prob_0$\\
Replacement & Pair the two decoded words & The pair $(X,Y')$ has the original marginals but may have dependent entries\\
Template step & Draw two words given a state & Each new word has its original law conditional on that state\\
Entropy increment & Fix the state and a set of positions & Average over a fresh word from the prescribed family\\
\bottomrule
\end{tabular}
\end{table*}

\section{A coupling at every cut}\label{sec:cut}
Suppose we have chosen a joint distribution for the two bits at
each coordinate. The distributions may be impossible to realize
simultaneously. For instance, two uniform words of even parity on
three bits can disagree surely at any one prescribed bit. Disagreement
everywhere would make them complements, which have opposite parity.
We need to make each choice conditional on what has already been read.

Reading both words forward would allow early choices to correlate
the two histories. Instead, read $Z$ forward and $Z'$ backward in
one fixed order on $[n]$. We use the construction of Demin
\cite[Lemma~2]{D1}, \cite[Lemma~2]{D2} and give the conditional
laws of the two missing segments explicitly. The second assertion
below isolates the consequence we need for the hidden bits.

\subsection{The word law}
Write $<,>$ in the chosen order. Prescribe marginal word laws
$\pi,\nu$ for $Z,Z'$. At $i$ the \emph{strict histories} are
$A=Z_{<i}$ and $B=Z'_{>i}$. For every pair $a,b$ of histories of
positive marginal probability, put
\begin{equation}\label{eq:pq}
 p=\pi_i(1\given a),\qquad q=\nu_i(1\given b),
\end{equation}
where $\pi_i$ is the forward conditional law and $\nu_i$ the
backward one. Choose a joint table $\tau_i^{a,b}$ with these
margins. Its entries and the full range of choices are
\begin{equation}\label{eq:table}
\begin{gathered}
\begin{array}{c|cc}
 &Z'_i=0&Z'_i=1\\ \hline
 Z_i=0 &\gamma=1-p-q+\theta&\delta=q-\theta\\
 Z_i=1 &\alpha=p-\theta&\theta
\end{array}\\
 [p+q-1]_+\le\theta\le\min(p,q).
\end{gathered}
\end{equation}
We suppress the histories on the table when they are understood.

\begin{lemma}[Opposite orders]\leavevmode\phantomsection\label{lem:cut}%
All these tables can be realized by a single coupling of $\pi,\nu$
with the following properties at every $i$.
\begin{enumerate}
\item $Z_{<i}$ and $Z'_{\ge i}$ are independent. Conditional on
$A,B$, the bit pair has table $\tau_i$.
\item Given $A,B,Z_i,Z'_i$, the segments $Z_{>i}$ and $Z'_{<i}$
are independent. The law of the first uses only $A,B,Z_i$ and
that of the second only $A,B,Z'_i$.
\item Given $Z,B$, the law of $Z'_i$ is row $Z_i$ of $\tau_i$
divided by its sum. Given $Z',A$, the law of $Z_i$ is column
$Z'_i$ divided by its sum.
\end{enumerate}
Conditional laws are asserted only on events of positive probability.
\end{lemma}

\begin{IEEEproof}
First draw all of $Z'$ from $\nu$. Generate $Z$ in forward order,
drawing $Z_i$ from the normalized column indexed by $Z'_i$.
Initially the empty prefix is independent of $Z'$. If $A$ is
independent of $Z'_{\ge i}$, then given $A,B$ the column is chosen
with its own mass. Thus the bit pair has law $\tau_i$ and a null
column is never used. Summing over $Z'_i$ leaves
$\pi_i(\cdot\given A)$ regardless of $B$. This gives the prescribed
law of $Z_{\le i}$ and its independence of $Z'_{>i}$, proving the
first assertion by induction.

On a path $z,z'$ in the product of the marginal supports, the
backward factors of $\nu(z')$ cancel all column denominators. The
joint probability is $\prod_j\tau_j(z_j,z'_j)$, with each table
evaluated on this path. Factor it at $i$ as
\begin{equation}\label{eq:factor}
 \pi(a)\nu(b)\tau_i(z_i,z'_i)\,K_- K_+ ,
\end{equation}
where $\pi(a),\nu(b)$ denote the history probabilities and
\begin{equation}\label{eq:missing}
\begin{aligned}
 K_-&=\prod_{j<i}\frac{\tau_j(z_j,z'_j)}
                              {\pi_j(z_j\given z_{<j})},\\
 K_+&=\prod_{j>i}\frac{\tau_j(z_j,z'_j)}
                              {\nu_j(z'_j\given z'_{>j})}.
\end{aligned}
\end{equation}
Starting next to the cut, $K_-$ generates $z'_{<i}$ backward by
rows, using $a,b,z'_i$. It never uses $z_i$ or $z_{>i}$. Likewise
$K_+$ generates $z_{>i}$ forward by columns from $a,b,z_i$.
Each product sums to one over its missing segment. At every step
the prescribed transition in the denominator has positive mass,
and an extension outside the other marginal support gets probability
zero. This proves the second assertion.

To reveal all of $Z$ with $B$ fixed, sum out $K_-$ in
\eqref{eq:factor}. The remaining factor $K_+$ is constant in $z'_i$,
so normalization gives the row law. Summing out $K_+$ gives the
column law in the reverse direction.
\end{IEEEproof}
\begin{figure}[!t]
\centering
\begin{tikzpicture}[x=.01\columnwidth,y=1em,
 box/.style={draw,font=\footnotesize,align=center,minimum height=3.6em,
 inner sep=1pt,line width=.5pt},
 known/.style={box,fill=black!8,minimum width=.373\columnwidth},
 kernel/.style={box,minimum width=.373\columnwidth},
 centerbit/.style={box,fill=black!8,minimum width=.16\columnwidth},
 arrow/.style={-{Stealth[length=4pt]},line width=.6pt}]
\node[known] (a) at (20,0) {Fixed prefix\\$A=Z_{<i}$};
\node[centerbit] (p) at (50,0) {$Z_i$};
\node[kernel] (kp) at (80,0) {$K_+$ draws $Z_{>i}$\\from $A,B,Z_i$};
\node[kernel] (km) at (20,-3.9) {$K_-$ draws $Z'_{<i}$\\from $A,B,Z'_i$};
\node[centerbit] (q) at (50,-3.9) {$Z'_i$};
\node[known] (b) at (80,-3.9) {Fixed suffix\\$B=Z'_{>i}$};
\draw[arrow] (a.north west) ++(0,.55) -- ++(97.3,0);
\draw[arrow] (b.south east) ++(0,-.55) -- ++(-97.3,0);
\end{tikzpicture}
\caption{The shaded data fix the cut. The arrows show the reading
orders. The two white segments are then conditionally independent,
but both kernels can use both histories.}
\label{fig:cut}
\end{figure}
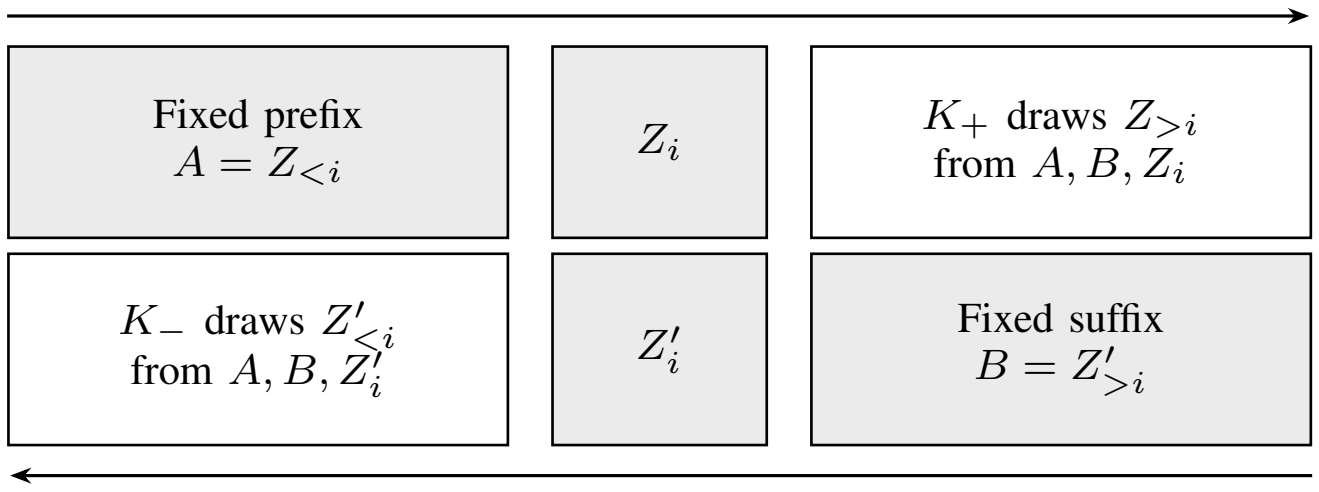

\subsection{What a zero can hide}\label{sec:hidden}
Use Lemma~\ref{lem:cut} for two readings $P,Q$ with the original
marginal laws of $P,W$, respectively. Decode $X$ from $P$ and
$Y'$ from $Q$. Thus $(P,X)$ has its original joint law and
$(Q,Y')$ has the original law of $(W,Y)$. We will complete both
pairs of inputs below. In particular, $Q$ need not equal the
reading $W$ that accompanies $P$ in the original experiment.

Now $A=P_{<i}$ and $B=Q_{>i}$. At fixed histories $a,b$ use
$p,q$ from \eqref{eq:pq} and set
\begin{equation}\label{eq:post}
\begin{aligned}
 u&=\Prob(X_i=1\given A=a,B=b,P_i=0),\\
 v&=\Prob(Y'_i=1\given A=a,B=b,Q_i=0).
\end{aligned}
\end{equation}
Here $\Prob$ is the coupling law. Set $u=0$ if $p=1$ and $v=0$
if $q=1$. In expectations over $A,B$,
letters such as $p,q,u,v$ denote these functions evaluated at the
realized histories. Since $p$ depends only on $A$ and $q$ only
on $B$, they are independent. Moreover,
\begin{equation}\label{eq:means}
\begin{gathered}
 \E p=\bar p,\qquad \E q=\bar q,\\
 \E[(1-p)u]=\E[(1-q)v]=\kappa .
\end{gathered}
\end{equation}
Indeed the first hidden mass is $\Prob(P_i=0,X_i=1)$, which
equals $\Prob_0(K_i=1)$. The other uses $(Q,Y')$.

Given the histories and $P_i=0$, further specifying $Q_i$ leaves
$u$ unchanged by the law of $K_+$ in Fig.~\ref{fig:cut}. The same
holds for $v$ when we specify $P_i$ on $Q_i=0$. If $\gamma>0$,
the two decoders on branch $00$ use independent missing segments.
The conditional law of $X_i,Y'_i$ there is a product with biases
$u,v$. Neither kernel can in general discard the opposite history.

\begin{example}[Dependence on the opposite history]\leavevmode\phantomsection\label{ex:posterior}%
In the natural order let
\[
 \X=\{0000,1110\},\qquad \Y=\{1000,1101\}.
\]
The third bit of $P$ identifies $X$, and the fourth bit of $W$
identifies $Y$. Use independent uniform inputs and choose
$\theta=\min(p,q)$ at every cut of the reading coupling.
At site 1 the first history is empty and $P_1=0$ surely. Yet
\begin{equation}\label{eq:other}
\begin{aligned}
 \Prob(X_1=1\given Q_{>1}=101)&=2/3,\\
 \Prob(X_1=1\given Q_{>1}=001)&=1/3.
\end{aligned}
\end{equation}
Indeed $Q_3Q_4=01$ in both cases. At site 2 the margins are
$1/4,1/2$, so the normalized columns give $P_2=1$ with probability
$1/2$ for $Q_2=1$ and zero for $Q_2=0$. At site 3 the bit $Q_3$ is
constant. The forward probability of $P_3=1$ is one if $P_2=1$
and $1/3$ otherwise, even given the entire $Q$. Averaging over
$P_2$ gives \eqref{eq:other} because $X_1=P_3$.

This example also separates $Q$ from $W$. The event $Q_3Q_4=01$
has probability $1/2$ and the table there has $11$ mass $1/4$
at bit 2. Otherwise $Q_2=0$. Both reading marginals give
probability $1/4$ to a one at this site. The $11$ mass is zero
for the original pair $(P,W)$, $1/16$ for independent draws
from the two marginals, and $1/8$ for the coupling $(P,Q)$.
\end{example}

\section{Replacement codes for two readings}\label{sec:replace}
Full recovery lets a receiver decode a word even if we replace its
partner after observing the readings. Such a replacement is useful
because, given $P$, the new reading for its owner can reveal
information about $Q$, the reading coupled to $P$. We deduct
this conditional mutual information from the cost of describing
the owner. The same principle applies with $P,Q$ interchanged.
We use the replacement identities and the two choices of side
information from \cite[Sec.~VIII]{Transport}, here without
conditioning on marks. Opposite reading orders change the
conditional laws needed for the deductions.

\subsection{Two old pairs and a new pair}
In the coupling of Section~\ref{sec:hidden}, the decoded pair
$(X,Y')$ belongs to $\X\times\Y$ on every outcome. Consequently,
\begin{equation}\label{eq:new}
 \widehat P=X\setminus Y',\qquad \widehat Q=Y'\setminus X
\end{equation}
determine $X$ and $Y'$, respectively. The new pair can have
dependent entries. To measure the cost of the two new readings
under the side information in \eqref{eq:L}, we need the old
partner of each owner.

Given $P=p^\circ$ and $Q=q^\circ$, use independent fresh
randomness to draw the old partners from the conditional laws
of the \emph{original} experiment,
\begin{equation}\label{eq:complete}
\begin{aligned}
 Y&\sim\Prob_0(Y\in\cdot\given P=p^\circ),\\
 X'&\sim\Prob_0(X\in\cdot\given W=q^\circ).
\end{aligned}
\end{equation}
The joint mass of $(P,Q,Y,X')$ at $(p^\circ,q^\circ,s,r)$ is
\[
\begin{aligned}
 &\Prob(P=p^\circ,Q=q^\circ)\\
 &\quad{}\cdot\Prob_0(Y=s\given P=p^\circ)
          \Prob_0(X=r\given W=q^\circ).
\end{aligned}
\]
The two completed pairs can be dependent. Form
$W,K$ from $X,Y$ and put $P'=X'\setminus Y'$, $K'=X'\cap Y'$.
The tuples
\[
 (X,Y,P,W,K),\qquad (X',Y',P',Q,K')
\]
each have the original joint law in the displayed order. For
example, the second draw restores the law of $(X,W)$ to $(X',Q)$.
The decoder already gives $Y'$ from $Q$, so $Q=Y'\setminus X'$
almost surely. This construction extends the original experiment
on the first tuple, which justifies retaining its notation.

\begin{lemma}[Replacement identities]\leavevmode\phantomsection\label{lem:replace}%
In the first completion,
\begin{equation}\label{eq:pair1}
\begin{aligned}
 H(X\given Y)&=H(\widehat P\given Y)-H(\widehat P\given P),\\
 s_X&=H(\widehat P\given W)-H(\widehat P\given P).
\end{aligned}
\end{equation}
In the second completion,
\begin{equation}\label{eq:pair2}
\begin{aligned}
 H(Y'\given X')&=H(\widehat Q\given X')-H(\widehat Q\given Q),\\
 s_Y&=H(\widehat Q\given P')-H(\widehat Q\given Q).
\end{aligned}
\end{equation}
\end{lemma}
\begin{IEEEproof}
For $T=Y$ or $W$, decoding $X$ from $\widehat P$ gives
\[
 H(\widehat P\given T)=H(X\given T)+H(\widehat P\given X,T).
\]
Now $(X,T)$ determines $P$ since $W$ determines $Y$. Given $P$,
the owner $X$ is fixed and $T$ is independent of $Q$ by
\eqref{eq:complete}. Thus $H(\widehat P\given X,T)=H(\widehat P\given P)$.
For $T=X'$ or $P'$ the pair $(Y',T)$ determines $Q$, since $P'$
determines $X'$. Given $Q$, the variable $T$ is independent of
$P$, which supplies $X$ in $\widehat Q$. This time the last entropy
is $H(\widehat Q\given Q)$. The second completion gives
$H(Y'\given P')=s_Y$ and $H(Y'\given X')=H(Y\given X)$.
\end{IEEEproof}

\subsection{Information to subtract}
To lower bound the common deductions in \eqref{eq:pair1} and
\eqref{eq:pair2}, consider a gate that opens with probability $c$.
An output bit equals one with probability $f$ if the gate opens,
and is zero otherwise. The mutual information between gate and
output is
\begin{equation}\label{eq:gate}
 J(c,f)=h(cf)-c\,h(f),\qquad 0\le c,f\le1 .
\end{equation}
This function also appears in \cite[eq.~(10)]{Costa} as $g(f,1-c)$.
It is nonnegative and concave in $c$ for fixed $f$. Throughout,
a weighted term $M J(z/M,f)$ for $0\le z\le M$ is zero at $M=0$.

\begin{lemma}[Information in one replacement bit]\leavevmode\phantomsection\label{lem:info}%
At a cut with table \eqref{eq:table} and posteriors \eqref{eq:post}, let
\begin{equation}\label{eq:I}
\begin{aligned}
 I_{1i}&=pJ(\alpha/p,1-v)\\
       &\quad+(1-p)uJ(\gamma/(1-p),1-v),\\
 I_{2i}&=qJ(\delta/q,1-u)\\
       &\quad+(1-q)vJ(\gamma/(1-q),1-u).
\end{aligned}
\end{equation}
Averaging over the strict histories at each cut gives
\begin{equation}\label{eq:deduct}
\begin{aligned}
 H(\widehat P\given P)&\ge\sum_i\E I_{1i},&
 H(\widehat Q\given Q)&\ge\sum_i\E I_{2i}.
\end{aligned}
\end{equation}
\end{lemma}
\begin{IEEEproof}
The two coupled readings determine both replacements. Expand the
information about $Q$ in reverse order. Keeping just bit $i$ of
the new reading at cut $i$ gives
\begin{align*}
 H(\widehat P\given P)
 &=I(\widehat P;Q\given P)\\
 &=\sum_i I(\widehat P;Q_i\given P,Q_{>i})\\
 &\ge\sum_i I(\widehat P_i;Q_i\given P,Q_{>i}).
\end{align*}
Fix all of $P$ and the strict history $B=Q_{>i}$. We know $X_i$.
By Lemma~\ref{lem:cut}, $Q_i$ has the normalized row law. After
revealing $Q_i$, the probability of $\widehat P_i=1$ is
$X_i(1-Q_i)(1-v)$. Indeed the kernel for $Q_{<i}$ given
$A,B,Q_i$ is unchanged by the extra information in $P$, so the
same $v$ applies.

When $X_i=0$, the output is constant. When $X_i=1$, the gate
is the event $Q_i=0$. Its probability is $\alpha/p$ for $P_i=1$
and $\gamma/(1-p)$ for $P_i=0$. At fixed histories, $P_i=1$
already implies $X_i=1$, whereas $P_i=0$ hides a one with
probability $u$. The two weights are therefore $p$ and $(1-p)u$.

Expanding $I(\widehat Q;P\given Q)$ forward and keeping
$\widehat Q_i$ gives the second bound. Given $Q,A$ we know $Y'_i$.
The normalized column gives the law of $P_i$, and the success
probability after its disclosure is $Y'_i(1-P_i)(1-u)$.
On $Y'_i=1$ the gate $P_i=0$ has probabilities $\delta/q$ and
$\gamma/(1-q)$ with weights $q$ and $(1-q)v$, respectively.
\end{IEEEproof}

Keeping only the current bit can lose information in both
directions. Take independent uniform inputs from
$\X=\{000,011\}$ and $\Y=\{000,110\}$. The last bit of $P$
and the first bit of $Q$ identify the two owners. Use the natural
order and $\theta=\min(p,q)$. At the middle cut both strict
histories are constant, $p=q=1/4$, and $P_2=Q_2$. On branch $00$
the two hidden bits are independent with biases $1/3$ each.
Thus $\Prob(X_2=Y'_2=1)=1/4+(3/4)(1/3)^2=1/3$, whereas the
original intersection has mass $\kappa=1/4$. In particular,
the unread bits $P_3=X_2$ and $Q_1=Y'_2$ are dependent if
we condition only on the strict histories.

Given $P$, only $P=001$ leaves $\widehat P$ uncertain. This
reading has probability $1/4$, and then $\widehat P_2$ is zero
with probability $1/3$. By symmetry,
$H(\widehat P\given P)=H(\widehat Q\given Q)=h(1/3)/4$.
Yet both sums in
\eqref{eq:deduct} vanish. The two middle bits of the readings
agree, and each replacement keeps the outer bits of its own
reading. The information about the new middle bit comes from
another position.

\subsection{Cost of describing a replacement}
We now bound the positive terms of the replacement identities.
For any real $s$, cross-entropy with a Bernoulli law of parameter
$1/(1+2^s)$ gives the affine bound
\begin{equation}\label{eq:code}
 h(z)\le L(s)+sz,\qquad L(s)=\log(1+2^{-s}).
\end{equation}
In a class of side information of probability $a$, let $b$ be the joint mass
of a one and membership in the class. Averaging \eqref{eq:code}
over the class bounds its contribution to conditional entropy
by $aL(s)+bs$, including when $a=0$.

At each coordinate fix eight real prices for all histories, in the order
\begin{equation}\label{eq:prices}
 s_1,B_1,A_1,\quad s_2,B_2,A_2,\quad\lambda_1,\lambda_2 .
\end{equation}
The first six parameters set the costs in \eqref{eq:code}.
The last two are multipliers for the hidden masses in
\eqref{eq:means}. Here $s_1,s_2$ denote prices, whereas $s_X,s_Y$
denote entropies. At fixed histories put
\begin{equation}\label{eq:ones}
\begin{aligned}
 o_1&=\alpha(1-v), & w_1&=\gamma u(1-v),\\
 o_2&=\delta(1-u), & w_2&=\gamma v(1-u).
\end{aligned}
\end{equation}
For example, a one in $\widehat P_i$ requires $X_i=1$ and $Y'_i=0$.
On branch $10$, $X_i=1$ is certain and $Y'_i=0$ has probability
$1-v$, giving mass $o_1$. A success with $P_i=0$ requires branch
$00$ and both hidden bit values.
Their conditional probabilities multiply, giving $w_1$. The
same argument partitions successes in $\widehat Q_i$ by $Q_i$.

Consider now the old partner $Y$. On $\widehat P_i=1$, the
condition $Y_i=0$ is equivalent to $P_i=1$. Thus the joint masses
of a success outside and inside $Y$ are $\E o_1,\E w_1$.
Use price $s_1$ outside, on a class of mass $1-y$. With $Y$ as
side information, use $B_1$ for all words with $Y_i=1$. Their
total probability is $y$. Given $W$ we know both $Y$ and $K$. On $Y\setminus K=W$ the bits of $\widehat P$ are zero
because $X$ vanishes there. Inside $Y$ only the bits on $K$
need coding, on a class of mass $\kappa$ with price $A_1$.

By conditional subadditivity and \eqref{eq:code},
\begin{equation}\label{eq:codes}
\begin{aligned}
 H(\widehat P\given Y)
 &\le\sum_i \big\{(1-y)L(s_1)+y L(B_1)\\
 &\hspace{29mm}+s_1\E o_1+B_1\E w_1\big\},\\
 H(\widehat P\given W)
 &\le\sum_i \big\{(1-y)L(s_1)+\kappa L(A_1)\\
 &\hspace{29mm}+s_1\E o_1+A_1\E w_1\big\}.
\end{aligned}
\end{equation}
For $\widehat Q$ the old partner is $X'$. The bounds conditional
on $X'$ and on $P'$ use $x$ in place of $y$ and subscript 2
in place of 1, with the same intersection mass $\kappa$.

\begin{proposition}[Reading bound]\leavevmode\phantomsection\label{prop:reading}%
At each coordinate put $k_j=(1-\mu)B_j+\mu A_j$ for $j=1,2$.
Define
\begin{equation}\label{eq:C}
\begin{aligned}
 C(x,y)={}&(1-y)L(s_1)+(1-x)L(s_2)\\
 &+(1-\mu)\{yL(B_1)+xL(B_2)\}\\
 &+xy\{\mu[L(A_1)+L(A_2)]+\lambda_1+\lambda_2\}.
\end{aligned}
\end{equation}
At fixed histories, abbreviate the right sides of \eqref{eq:I}
as $I_1,I_2$ and set
\begin{equation}\label{eq:F}
\begin{aligned}
 F_0(p,q,\theta;u,v)={}&s_1o_1+s_2o_2+k_1w_1+k_2w_2\\
 &-\lambda_1(1-p)u-\lambda_2(1-q)v\\
 &-I_1-I_2 .
\end{aligned}
\end{equation}
Then the first term in \eqref{eq:master} satisfies
\begin{equation}\label{eq:out}
\begin{aligned}
 &\Out+\beta\{H(P)+H(W)\}\\
 &\quad\le \sum_i \big\{C(x,y)+
       \E[F_0+\beta\{h(p)+h(q)\}]\big\}.
\end{aligned}
\end{equation}
\end{proposition}
\begin{IEEEproof}
In each of \eqref{eq:pair1} and \eqref{eq:pair2}, weight the first
line by $1-\mu$ and the second by $\mu$. The left sides sum to
$\Out$, and each deduction has total weight one. Use
\eqref{eq:deduct}, \eqref{eq:codes} and the two corresponding
bounds for $\widehat Q$. The multipliers add
\[
 \lambda_1\{\kappa-\E[(1-p)u]\}
 +\lambda_2\{\kappa-\E[(1-q)v]\}
\]
at each coordinate. This is zero by \eqref{eq:means}. It lets
us keep the two mean constraints when we bound the cost at
individual histories. Finally, the chain rules give
$H(P)=\sum_i\E h(p)$ and $H(W)=H(Q)=\sum_i\E h(q)$.
\end{IEEEproof}

\subsection{Choosing a table before the posteriors are known}\label{sec:nested}
There is a timing issue in \eqref{eq:out}. The marginal laws fix
$p,q$ at every pair of histories. We may use them to choose $\theta$.
But $u,v$ also depend on choices at \emph{other} cuts through the
two kernels in \eqref{eq:missing}. We need an upper bound for a
single chosen table that works for every $u,v$. We use the
scalar envelope and nested maximizations of
\cite[App.~B and supplementary proofs]{Transport}.
By Lemma~\ref{lem:cut}, at each pair of strict histories
\[
 \Prob(P_i=Q_i=0,\,X_i=Y'_i=1\given A,B)=\gamma uv .
\]
This identity also covers an empty $00$ cell.

For mass $M\ge0$, open mass $0\le z\le M$ and real costs $a,b$,
let
\begin{equation}\label{eq:envelope}
\begin{aligned}
 \Env(M,z,a,b)=\max_{0\le f\le1}
 \big\{&fa+(1-f)b\\
       &-M J(z/M,f)\big\}.
\end{aligned}
\end{equation}
The maximum is nondecreasing in each cost and satisfies
$\Env(0,0,a,b)=\max(a,b)$ by our zero-mass convention.

\begin{lemma}[Two scalar bounds]\leavevmode\phantomsection\label{lem:scalar}%
For every $0<r<1$, $\Env(M,z,a,b)$ is at most the smaller of
$\max(a,b)$ and
\begin{equation}\label{eq:scalar}
\begin{aligned}
 &\max(a,b-z\log r)\\
 &\qquad -(M-z)\log(1-r)-M h(z/M),
\end{aligned}
\end{equation}
where the last term is zero for $M=0$.
\end{lemma}
\begin{IEEEproof}
Dropping the information gives the first bound. For the second,
assume $M>0$ and compute the same information by conditioning the
gate on the output. A success identifies the gate. On failure,
the open and closed masses are $z(1-f)$ and $M-z$. Hence
\begin{align*}
 M J(z/M,f)
 &= M h(z/M)\\
 &\quad -(M-zf)h\big(z(1-f)/(M-zf)\big).
\end{align*}
The product on the last line is zero if failure is impossible.
It is at most $-z(1-f)\log r-(M-z)\log(1-r)$ by cross entropy.
Inserting this into \eqref{eq:envelope} leaves an affine upper
bound in $f$. Its larger endpoint gives \eqref{eq:scalar}.
Both bounds agree at zero mass.
\end{IEEEproof}

Four copies of \eqref{eq:envelope} suffice. The inner two handle
the events in which a zero conceals a one. The inner costs enter
the outer expressions with posterior weights $u$ and $v$, respectively.

\begin{lemma}[A bound uniform in both posteriors]\leavevmode\phantomsection\label{lem:nested}%
For each $p,q$ choose any feasible $\theta$, any $d\in\mathbb R$
and any $e\ge0$. Define
\begin{equation}\label{eq:nest}
\begin{aligned}
 N_1={}&\gamma(d-e)-(1-p)\lambda_1\\
       &+\Env(1-p,\gamma,\gamma(k_1-d),0),\\
 N_2={}&-\gamma d-(1-q)\lambda_2\\
       &+\Env(1-q,\gamma,\gamma(k_2+d-e),0),\\
 F(p,q)={}&\gamma e+\Env(q,\delta,\delta s_2,N_1)\\
          &+\Env(p,\alpha,\alpha s_1,N_2).
\end{aligned}
\end{equation}
Then $F_0(p,q,\theta;u,v)\le F(p,q)$ for all $u,v\in[0,1]$.
\end{lemma}
\begin{IEEEproof}
The prices of $u(1-v)$ and $v(1-u)$ in \eqref{eq:F} share
the factor $\gamma$. Supply the two inner maxima with slopes
$k_1-d$ and $k_2+d-e$ in place of $k_1,k_2$, and add
$\gamma\{(d-e)u-dv+e\}$. The change in $F_0$ is
\begin{align*}
 \gamma\{&-d u(1-v)+(d-e)v(1-u)\\
         &+(d-e)u-dv+e\}=\gamma e(1-u)(1-v)\ge0 .
\end{align*}
Thus $d$ redistributes cost exactly. The slack controlled by $e$
vanishes when either posterior equals one.

Inside the modified expression, the terms
\begin{align*}
 u\big\{&\gamma(d-e)-(1-p)\lambda_1+\gamma(k_1-d)(1-v)\\
        &-(1-p)J(\gamma/(1-p),1-v)\big\}
\end{align*}
are at most $uN_1$ by setting $f=1-v$ in the first inner
maximum. Likewise the terms
\begin{align*}
 v\big\{&-\gamma d-(1-q)\lambda_2+\gamma(k_2+d-e)(1-u)\\
        &-(1-q)J(\gamma/(1-q),1-u)\big\}
\end{align*}
are at most $vN_2$ with $f=1-u$. We now have $\gamma e$ plus
the two expressions
\begin{align*}
 &(1-u)\delta s_2+uN_1-qJ(\delta/q,1-u),\\
 &(1-v)\alpha s_1+vN_2-pJ(\alpha/p,1-v).
\end{align*}
In the first, $f=1-u$ leaves weight $u$ on $N_1$, so $N_1$
belongs with the mass $q$. The second pairs $N_2$ with $p$.
The outer maxima give the claim. Since $\delta\le q$,
$\alpha\le p$ and $\gamma\le\min(1-p,1-q)$, each open mass
lies in the required interval even for a deterministic bit.
\end{IEEEproof}

\begin{example}[The outer costs cannot be exchanged]\leavevmode\phantomsection\label{ex:swap}%
Take independent uniform inputs on $\X=\{00,11\}$ and
$\Y=\{01\}$. The first bit of $P$ identifies $X$, and $Y$ is
fixed. Use the natural order and $\theta=0$ at both cuts.
At site 2, $P_2=0$ and $Q_2$ is a fair bit independent of $P_1$.
Thus $p=0$, $q=1/2$, $u=P_1$ and $v=1$. Set $s_2=2$,
$\lambda_2=-2$ and all other prices and $d,e$ to zero.
The gate terms vanish, so $F_0=2-P_1$ has mean $3/2$.
We have $N_1=0$, $N_2=1$ and $F=2$. Swapping $N_1,N_2$ in
the outer calls would give only one at both histories.

The same example explains why the multipliers in \eqref{eq:prices}
are fixed across histories. Here $\kappa=1/2$. Letting
$\lambda_1=P_1$ would give
$\E[\lambda_1\{\kappa-(1-p)u\}]=-1/4$ in place of zero.
\end{example}

The triple $(\theta,d,e)$ may therefore be fixed for each pair
$p,q$ before drawing the readings. After Lemma~\ref{lem:cut}
realizes the tables, the bound applies to the actual posteriors.
Only $\theta$ affects the coupling.

\section{Alternating ordered templates}\label{sec:templates}
We turn to the second term in \eqref{eq:master}. In Sections~\ref{sec:templates}
and~\ref{sec:transfer} we need only a cancellative pair $\X,\Y$
and independent $X,Y$ with arbitrary laws on these families.
We use \eqref{eq:projections} and write $R=H(X)+H(Y)$,
$x=\Prob(X_i=1)$ and $y=\Prob(Y_i=1)$ under the chosen laws.
We seek a bound on
\begin{equation}\label{eq:projectiontarget}
 (\Delta_X-t_0H(X))+(\Delta_Y-t_0H(Y)).
\end{equation}
For a recovering pair this equals $\Tem$ by \eqref{eq:recover}.
The argument works for every $0\le t_0\le1$.

A single word $s\in\Y$ serves as a template for observing $X$.
The exterior $X_{s^c}$ determines $X$, so it carries all $H(X)$
bits. Observing the interior $X_s$ leaves $H(X)-H(X_s)$ bits unknown on average.
To subtract a fraction of the exterior entropy from this uncertainty,
we seek two chain rules that spend entropy at the same positions.
A second template gives us a set of such positions. We then have
to preserve their order long enough to use both chain rules.
The three blocks and the coupling with least overlap come from
\cite[Sec.~VII]{Transport}. There the middle block is sorted by
index. Passing on its order will let us compare the entropy
increments at successive steps.

\subsection{A step of the chain}
A state of type $Y$ is $(Y^+,Y^-,O)$, two words of $\Y$ and a
permutation of $[n]$ written as a list. We restrict each word to its marginal support. The order $O$
records how the words were generated, with $Y^+$ read forward
and $Y^-$ in reverse. Define
\[
 M_Y=[n]\setminus(Y^+\cup Y^-).
\]
Call $i$ \emph{active} in this state if $i\in M_Y$.
Define $X$ states and $M_X$ by exchanging the families.

\begin{figure}[!t]
\centering
\begin{tikzpicture}[x=.01\columnwidth,y=1em,
 frame/.style={draw,font=\footnotesize,align=center,inner sep=1pt,
 minimum height=4.3em,line width=.55pt},
 flow/.style={-{Stealth[length=4pt]},line width=.65pt}]
\node[frame,minimum width=.24\columnwidth] (a) at (14,0)
 {$Y^-$\\increasing};
\node[frame,minimum width=.42\columnwidth,fill=black!8] (m) at (50,0)
 {$M_Y$\\in the order inherited from $O$};
\node[frame,minimum width=.24\columnwidth] (b) at (86,0)
 {$Y^+\setminus Y^-$\\increasing};
\draw[flow] (2,2.7) -- (98,2.7)
  node[midway,above,font=\footnotesize] {$X^+$ reads $O'$ forward};
\draw[flow] (98,-2.7) -- (2,-2.7)
  node[midway,below,font=\footnotesize] {$X^-$ reads $O'$ backward};
\end{tikzpicture}
\caption{The $X$ step uses the same three blocks in both directions.
By the time either word enters its last block, it has revealed the
entire exterior of one template.}
\label{fig:blocks}
\end{figure}
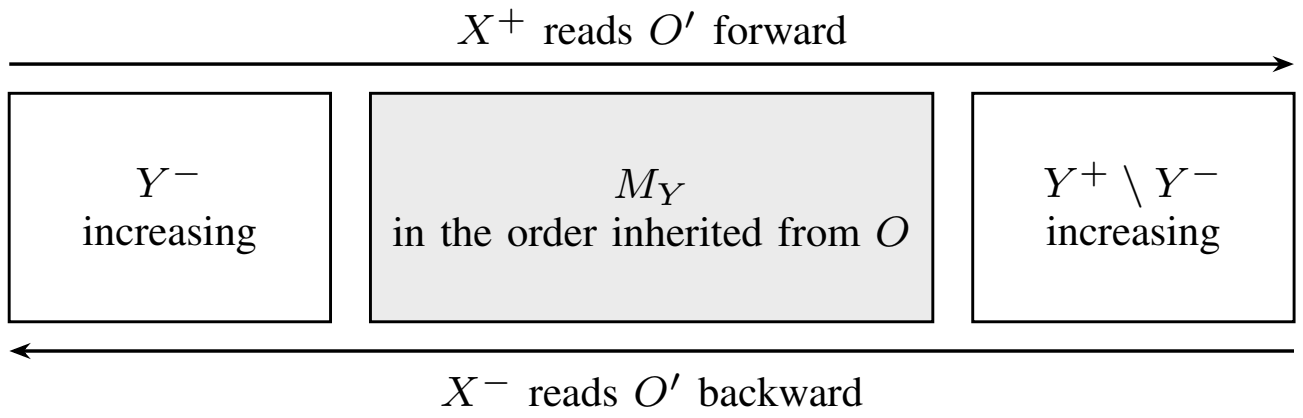

An \emph{$X$ step} takes a $Y$ state to an $X$ state. First fix
the incoming state $\sigma=(Y^+,Y^-,O)$. Order the coordinates as
in Fig.~\ref{fig:blocks}. The new order $O'$ starts with $Y^-$,
puts $M_Y$ next in its old relative order, and ends with
$Y^+\setminus Y^-$. Use increasing order within both outer blocks.
Couple two copies of the law of $X$ by Lemma~\ref{lem:cut} in
order $O'$, reading $X^+$ forward and $X^-$ backward. At each cut
write $U,V$ for the conditional one-probabilities from the two
strict histories. Choose the least possible overlap
$\theta=[U+V-1]_+$ and output $(X^+,X^-,O')$. A $Y$ step uses
the same rule with the families exchanged.

\begin{lemma}[One step]\leavevmode\phantomsection\label{lem:step}%
Given any incoming $Y$ state, each new word has the original
law of $X$. Conditional on this same state $\sigma$, the biases
$U,V$ at site $i$ are independent and each has mean $x$.
Given also the two strict histories, the
probability of $i\in M_X$ is
\begin{equation}\label{eq:m}
 m(U,V)=[1-U-V]_+ .
\end{equation}
If $i\notin M_Y$, at least one of $U,V$ takes values only in
$\{0,1\}$. These conclusions apply with the families interchanged
at a $Y$ step.
\end{lemma}
\begin{IEEEproof}
The word laws and independence follow from Lemma~\ref{lem:cut}
at the fixed order $O'$. Iterated expectation gives the two means.
The table with least $11$ mass also minimizes the $00$ mass,
which equals \eqref{eq:m}. On the first block, the reverse history
already includes the entire exterior of $Y^-$. Cancellation
determines $X^-$, so $V$ is zero or one. On the last block the
forward history contains $Y^-\cup M_Y$, hence the exterior of
$Y^+$. Now $U$ is zero or one.
\end{IEEEproof}

This explains the outer blocks. Outside the middle, one of the
two words has become predictable. Inside it, both can still carry
entropy. We will use the convexity of $m$ to bound the cost there.

\subsection{A stationary pair of distributions}
Let $K_X,K_Y$ denote the transition kernels for $X$ and $Y$ steps,
respectively. We use distributions $\pi_Y,\pi_X$ on the two
finite state spaces satisfying
\begin{equation}\label{eq:stationary}
 \pi_Y K_X=\pi_X,\qquad \pi_X K_Y=\pi_Y .
\end{equation}
To see existence, put $T=K_X K_Y$ and choose any law $\eta$
on $Y$ states. The averages
$\eta_m=m^{-1}\sum_{j=0}^{m-1}\eta T^j$ have a convergent
subsequence by compactness. Its limit $\pi_Y$ is invariant
because $\eta_m T-\eta_m=(\eta T^m-\eta)/m$ tends to zero. Take
$\pi_X=\pi_Y K_X$. This suffices even when there are several
closed classes. On the disjoint union of the two state spaces,
putting mass $1/2$ on each type and using $\pi_X,\pi_Y$ within
types gives a stationary law for the alternating chain.

Under $\pi_Y$ each word separately has the prescribed law of $Y$,
by averaging Lemma~\ref{lem:step} over the preceding $X$ state.
The corresponding assertion holds under $\pi_X$. We always fix
the incoming state before applying the cut lemma. The conditional
laws of the biases depend on the order. Mixing over states can
therefore destroy independence, even though both means stay
fixed. For example, take both input laws uniform on the two
singletons in Section~\ref{sec:intro}. The new order $O'$ starts
with the singleton $Y^-$, equally likely to be 1 or 2. At site 1,
if the order starts with 1 then $U=1/2$ and $V\in\{0,1\}$,
since the reverse history already identifies the word.
Starting with 2 interchanges the roles. Each bias equals
$1/2$ with probability $1/2$, but they never both do.
In general we use no joint independence of the templates
and their stored order.

\subsection{Three increments of entropy}
Fix $\sigma=(Y^+,Y^-,O)$ again. Let $L_i,R_i$ be the sets
strictly before and after $i$ in the \emph{stored} order $O$.
For the entropies below, $Z$ is a fresh word of law $X$.
The templates specify which positions to observe. The averaging
includes the values of all observed bits of $Z$. Each entropy is a number assigned to $\sigma$.

The \emph{exterior} increments are
\begin{equation}\label{eq:ext}
\begin{aligned}
 e_i^+&=H(Z_i\given Z_{L_i\setminus Y^+}),\\
 e_i^-&=H(Z_i\given Z_{R_i\setminus Y^-}).
\end{aligned}
\end{equation}
These are defined even at positions inside a template. To measure
the uncertainty left by one interior, reveal it at the start and
then read the \emph{middle}. For $i\in M_Y$ put
\begin{equation}\label{eq:mid}
\begin{aligned}
 f_i^+&=H(Z_i\given Z_{Y^-},Z_{L_i\cap M_Y}),\\
 f_i^-&=H(Z_i\given Z_{Y^+},Z_{R_i\cap M_Y}),
\end{aligned}
\end{equation}
and put $f_i^\pm=0$ elsewhere. Finally, the increments from the
\emph{next} step use $O'$ and its reverse. At site $i$ put
\begin{equation}\label{eq:next}
 g_i^+=\E[h(U)\given\sigma],\qquad
 g_i^-=\E[h(V)\given\sigma].
\end{equation}
They are chain-rule increments of the same word law because
each word has that law conditional on $\sigma$.

\begin{lemma}[Aligned increments]\leavevmode\phantomsection\label{lem:aligned}%
At each $Y$ state,
\begin{equation}\label{eq:extsum}
 \sum_{i\notin Y^+}e_i^+=\sum_{i\notin Y^-}e_i^-=H(X).
\end{equation}
For each direction, averaging over states gives
\begin{equation}\label{eq:midsum}
 \E_{\pi_Y}\sum_{i\in M_Y} f_i^\pm=\Delta_X .
\end{equation}
At every active position of every state,
\begin{equation}\label{eq:align}
\begin{aligned}
 f_i^+&\le e_i^+,& f_i^+&=g_i^+,\\
 f_i^-&\le e_i^-,& f_i^-&\le g_i^-.
\end{aligned}
\end{equation}
The same conclusions hold for $X$ states with the roles reversed.
\end{lemma}
\begin{IEEEproof}
Each exterior determines $Z$, so its chain rule gives
\eqref{eq:extsum}. For the forward middle,
\begin{align*}
 \sum_{i\in M_Y} f_i^+
 &=H(Z_{M_Y}\given Z_{Y^-})\\
 &=H(X)-H(Z_{Y^-})
\end{align*}
since $M_Y\cup Y^-$ contains the exterior of $Y^+$. The reverse
sum is $H(X)-H(Z_{Y^+})$. Use the individual template marginals
in \eqref{eq:projections} to obtain \eqref{eq:midsum}.

The earlier exterior $L_i\setminus Y^+$ is contained in
$Y^-\cup(L_i\cap M_Y)$, and the later exterior $R_i\setminus Y^-$
is contained in $Y^+\cup(R_i\cap M_Y)$. These inclusions prove
the comparisons with $e_i^\pm$ because more conditioning reduces
entropy. By inheritance of $O$ on $M_Y$, the forward history in
the next step sees exactly $Y^-\cup(L_i\cap M_Y)$. The reverse
history sees $(Y^+\setminus Y^-)\cup(R_i\cap M_Y)$. The omission of $Y^+\cap Y^-$ explains why only the forward
direction gives equality in general.
\end{IEEEproof}

To see strict inequality, take uniform laws on
$\X=\{\varnothing,\{1,2\}\}$ and $\Y=\{\{2,3\},\{2,4\}\}$.
Bits 1 and 3 of the respective differences identify their owners.
When $Y^-=\{2,3\}$ and $Y^+=\{2,4\}$, the new list is
$(2,3\mid1\mid4)$ for every $O$. At site 1 the reverse history
sees only bit 4, whereas $f_1^-$ also conditions on bit 2.
Thus $g_1^-=1$ and $f_1^-=0$. Under $\pi_Y$ this pair of templates has
probability $1/4$. Indeed, the two possible $Y$ words differ
in two places. At either place one of the opposite histories
already distinguishes them. Every table is therefore a product,
so the two words are independent by the path formula.

\begin{example}[Why the middle order matters]\leavevmode\phantomsection\label{ex:order}%
Use uniform laws on $\X=\{\{1\},\{2\}\}$ and
$\Y=\{\{3\},\{4\}\}$. The families use disjoint coordinates,
so both readings recover their owners. Consider the templates
$Y^-=\{3\}$ and $Y^+=\{4\}$. Their middle block can have order
$(1,2)$ or $(2,1)$. Under $\pi_Y$, each of these relative orders
together with the specified templates has probability $1/8$.
Indeed, $O$ starts with the single position
in the preceding $X^-$, equally likely to be 1 or 2. Given that
preceding state, the two $Y$ words are independent and uniform
by the two-position argument above.

When 2 precedes 1, $O'=(3\mid2,1\mid4)$ and
$e_2^+=f_2^+=g_2^+=1$. When 1 precedes 2, all three increments
at 2 vanish.

Now suppose 2 precedes 1 in $O$ but we sort the middle into
increasing order. The next forward history at 2 contains bit 1,
which determines bit 2.
Thus $g_2^+$ falls to zero while $f_2^+$ remains one. Changing
the order in $f^+$ as well would break the other comparison.
At site 1 the changed $f_1^+$ is one, whereas $e_1^+=0$ because
bit 2 is earlier in $O$.
\end{example}

\section{Transferring entropy between steps}\label{sec:transfer}
To bound $\Delta_X-t_0H(X)$ we subtract $t_0$ times the exterior
increment wherever a given template misses. We pay for a middle
increment only where both templates miss. We condition on the
preceding state and just one history to transfer the deduction
to these common misses. Its size then depends on how likely the
other template is to miss the position as well.

\subsection{The two factors stored by a state}
Fix an $X$ step and a site. All probabilities in this subsection
are conditional on its incoming $Y$ state. Recall the independent
biases $U,V$ of Lemma~\ref{lem:step}. Holding one bias fixed, define
\begin{equation}\label{eq:factors}
\begin{aligned}
 m_U&=\E_V m(U,V),&
 z_U&=\left[1-\frac{t_0(1-U)}{m_U}\right]_+,\\
 m_V&=\E_U m(U,V),&
 z_V&=\left[1-\frac{t_0(1-V)}{m_V}\right]_+ .
\end{aligned}
\end{equation}
Set the factor $z_U$ or $z_V$ to zero whenever its denominator is
zero. The ratio in $z_U$ spreads the deduction on the event
$X_i^+=0$ over the smaller event $i\in M_X$. We justify this
transfer below.

Define $r(a)=[1-t_0/(1-a)]_+$ for $0\le a<1$, and $r(1)=0$.
Write $r_X=r(x)$, $r_Y=r(y)$.
\begin{lemma}[Range of the factors]\leavevmode\phantomsection\label{lem:range}%
The probabilities of $i\in M_X$ given the forward or the backward
strict history alone are $m_U$ or $m_V$, respectively. Both
factors belong to $[0,r_X]$. If one of the two biases takes
values only in $\{0,1\}$, then
\begin{equation}\label{eq:inactive}
\begin{gathered}
 \Prob(i\in M_X\given\sigma)=(1-x)^2,\\
 z_U=z_V=r_X\quad\text{almost surely on } i\in M_X .
\end{gathered}
\end{equation}
The analogous statements hold for a $Y$ step.
\end{lemma}
\begin{IEEEproof}
The two strict histories are independent given $\sigma$, so the
averages in \eqref{eq:factors} give the stated conditional
probabilities. Since $[1-u-v]_+\le(1-u)(1-v)$,
\begin{equation}\label{eq:massupper}
 m_U\le(1-U)(1-x),\quad m_V\le(1-V)(1-x).
\end{equation}
For positive masses the upper bounds on $z_U,z_V$ follow by
division. If $x=1$ both masses vanish. When one bias is supported
on the endpoints, $m(U,V)=(1-U)(1-V)$ almost surely, so both
bounds in \eqref{eq:massupper} are equalities. Averaging gives the
first part of \eqref{eq:inactive}. On the middle event both masses
are positive almost surely, giving the second part.
\end{IEEEproof}

We can recover both factors from $(X^+,X^-,O')$ alone. The
stored order and the prefix of $X^+$ determine $U$.
For $m_U$ we also need the \emph{distribution} of $V$. This is
the distribution of a reverse bias under the law of $X$ in order
$O'$, the same for every incoming state that produces $O'$.
Thus $z_U$ can be recovered without knowing which state preceded
this one. Read the reverse history of $X^-$ to obtain $z_V$ in
the same way.

\subsection{A deduction paid on common misses}
Consider two steps
\[
 X\text{ state}\ \longrightarrow\
 (Y^+,Y^-,O)\ \longrightarrow\ (X^+,X^-,O').
\]
At a given site let $\ell_+,\ell_-$ denote the two factors of
the intervening $Y$ state, obtained from \eqref{eq:factors} in
the \emph{preceding} $Y$ step. They lie in $[0,r_Y]$. Here
$U,V$ in \eqref{eq:factors} are the forward and reverse biases
of $Y^+,Y^-$, respectively, in order $O$. The increments $g_i^\pm$ in \eqref{eq:next} refer to the
\emph{following} $X$ step. Both pairs are functions of the same
intervening state. Define its contribution by
\begin{equation}\label{eq:reward}
 \mathcal W_{X,i}=
 \tfrac12\ind_{\{i\in M_Y\}}(\ell_+g_i^++\ell_-g_i^-).
\end{equation}
Define $\mathcal W_{Y,i}$ on $X$ states by interchanging $X,Y$.

\begin{lemma}[Transfer]\leavevmode\phantomsection\label{lem:transfer}%
For any pair of state laws satisfying \eqref{eq:stationary},
\begin{equation}\label{eq:transfer}
\begin{aligned}
 \Delta_X-t_0 H(X)&\le\sum_i\E_{\pi_Y}\mathcal W_{X,i},\\
 \Delta_Y-t_0 H(Y)&\le\sum_i\E_{\pi_X}\mathcal W_{Y,i}.
\end{aligned}
\end{equation}
\end{lemma}
\begin{IEEEproof}
By \eqref{eq:extsum} and \eqref{eq:midsum}, $\Delta_X-t_0 H(X)$
is the sum over $i$ of the expected values of
\begin{equation}\label{eq:debit}
 \ind_{\{i\in M_Y\}}f_i^+
 - t_0\ind_{\{i\notin Y^+\}}e_i^+ .
\end{equation}
Generate the $Y$ state by starting from $\pi_X$ and making one
$Y$ step. Condition on the preceding $X$ state and the strict
forward history of $Y^+$ at $i$. Denote this information by
$\mathcal H$. The previous state fixes $O$ and hence $L_i$.
The history tells us $L_i\cap Y^+$. Thus $\mathcal H$ fixes the
set $L_i\setminus Y^+$ and the number $e_i^+$, even though it
need not fix $f_i^+$.

Write $U,m_U$ for the bias and mass in this $Y$ step. The events
$i\notin Y^+$ and $i\in M_Y$ have conditional probabilities
$1-U$ and $m_U$, respectively. For $m_U>0$ put
$c=t_0(1-U)/m_U$. The conditional expectation of \eqref{eq:debit}
is exactly
\begin{equation}\label{eq:move}
 \E\big[\ind_{\{i\in M_Y\}}(f_i^+-c e_i^+)
             \given\mathcal H\big],
\end{equation}
because $c\,m_U e_i^+=t_0(1-U)e_i^+$. We have moved only the
exterior deduction. On the middle event \eqref{eq:align} gives
\[
 f_i^+-c e_i^+\le(1-c)f_i^+\le [1-c]_+ g_i^+ .
\]
Here $[1-c]_+=\ell_+$. If $m_U=0$, the positive term in
\eqref{eq:debit} vanishes almost surely under the conditioning
and the other term is nonpositive. In either case the conditional
expectation is bounded by that of
$\ind_{\{i\in M_Y\}}\ell_+g_i^+$.

For the reverse direction condition instead on the preceding
$X$ state and the strict reverse history of $Y^-$. This fixes
$R_i\setminus Y^-$ and $e_i^-$. The probabilities are $1-V,m_V$.
Use $f_i^-\le e_i^-$ and $f_i^-\le g_i^-$ to get the bound with
$\ell_-g_i^-$. Take expectations, sum over the sites and
average the two directions. The intervening state has law $\pi_Y$, giving the
first line of \eqref{eq:transfer}. Beginning with $\pi_Y$ and
making an $X$ step proves the second line.
\end{IEEEproof}

The dependence in \eqref{eq:reward} matters even after we condition
on a common miss. Write $12$ for $\{1,2\}$ and similarly for other
sets. With uniform inputs on $\X=\{12,3\}$ and $\Y=\{23,4,134\}$,
take $i=1$ and $t_0=9/100$. In stationarity, the smaller values
of $\ell_+$ occur only where $g_1^+=0$ on $1\in M_Y$. The same
holds in reverse. Replacing each product by the product of the
two conditional means would underestimate $\E_{\pi_Y}\mathcal W_{X,1}$
by $53/94000$ after weighting by the probability of a common miss.
Section \ref{sup:memory} of the \emph{Supplementary Proofs} gives the calculation. We next separate
the two factors by an inequality that retains their dependence.

\subsection{A potential for the next step}
If a state carries a factor $\ell$ and the following step has
entropy increment $g$, we can charge part of $\ell g$ to the
state and the rest to the step. A convex function $b$ determines
this division. If $b$ is linear, then $zg-b(z)$ attains its
maximum at an endpoint of the interval of factors $z$. A change
of slope lets an interior point maximize this expression for a
range of increments $g$.

At each coordinate choose continuous, nonnegative, nondecreasing
convex functions $b_X,b_Y$ on $[0,R_X],[0,R_Y]$ respectively,
where
\begin{equation}\label{eq:domain}
 0<R_X,R_Y\le1,\qquad R_X\ge r_Y,\qquad R_Y\ge r_X.
\end{equation}
The subscript names the \emph{next} family to be drawn. Thus
$b_X$ acts on a $Y$ state and must cover factors as large as
$r_Y$. Define its restricted convex conjugate by
\begin{equation}\label{eq:conjugate}
 b_X^*(g)=\max_{0\le z\le R_X}\{zg-b_X(z)\}.
\end{equation}
The maximum exists by continuity. As a maximum of affine functions
of slopes in $[0,R_X]$, $b_X^*$ is convex, nondecreasing and
$R_X$-Lipschitz. By definition, $zg\le b_X(z)+b_X^*(g)$.
The certificate uses piecewise linear functions, for which the
maximum can be taken over the breakpoints and endpoints. The
same statements apply to $b_Y$.

Choose real shifts $d_X,d_Y$ with
\begin{equation}\label{eq:shift}
 b_X(0)+d_X\ge0,\qquad b_Y(0)+d_Y\ge0.
\end{equation}
A shift by $d$ changes the conjugate by $-d$. These shifts
let us balance costs on active and inactive sites separately.
Condition \eqref{eq:shift} keeps the shifted functions nonnegative,
which we will need when rounding a mass upward.
The potentials at the current site are
\begin{equation}\label{eq:pot}
\begin{aligned}
 \Phi_Y&=\ind_{\{i\in M_Y\}}
    \left(\frac{b_X(\ell_+)+b_X(\ell_-)}2+d_X\right),\\
 \Phi_X&=\ind_{\{i\in M_X\}}
    \left(\frac{b_Y(z_U)+b_Y(z_V)}2+d_Y\right).
\end{aligned}
\end{equation}
In an $X$ step, the incoming state carries $\ell_+,\ell_-$.
The outgoing factors $z_U,z_V$ use the forward and reverse
biases of $X^+,X^-$, respectively, in order $O'$. They are the
incoming factors for the next $Y$ step.

\subsection{Prices for the two types of steps}
We bound the contribution of an $X$ step plus the expected
change in potential. At an inactive site only the new potential
can contribute. Its price is
\begin{equation}\label{eq:inactiveprice}
 J_X=(1-x)^2\{b_Y(r_X)+d_Y\}.
\end{equation}
At an active site take independent $U,V$ of finite support
in $[0,1]$ with means $x,x$. Use \eqref{eq:m} and \eqref{eq:factors}
to evaluate the price
\begin{equation}\label{eq:activeprice}
\begin{aligned}
 A_X(U,V)={}&\tfrac12\{b_X^*(\E h(U))+b_X^*(\E h(V))\}\\
 &+\tfrac12\E_U[m_U\{b_Y(z_U)+d_Y\}]\\
 &+\tfrac12\E_V[m_V\{b_Y(z_V)+d_Y\}]-d_X .
\end{aligned}
\end{equation}
This is a function of the two laws. Write $J_Y,A_Y$ for the
versions with $X,x$ and $Y,y$ interchanged. Put
\begin{equation}\label{eq:pricesT}
 T_X=\max\{J_X,\sup A_X\},\quad
 T_Y=\max\{J_Y,\sup A_Y\},
\end{equation}
where the suprema use the indicated independent laws of means
$x,x$ or $y,y$, respectively. In an active $X$ step we subtract $d_X$ in full and pay $d_Y$
only on a common miss. Neither branch dominates in general.
For example, take $x=y=1/2$, $R_X=R_Y=1$ and
$b_X=b_Y=0$, $d_Y=0$. Then $J_X=0$, while
$\sup A_X=1-d_X$ since $b_X^*(g)=g$ for $g\ge0$ and constant
biases $U=V=1/2$ give one bit each. Choosing $d_X=0$ or $2$
reverses the comparison.

\begin{theorem}[Ordered templates]\leavevmode\phantomsection\label{thm:templates}%
Let $X,Y$ be independent with any laws on a cancellative pair.
Fix $0\le t_0\le1$. Choose the two functions and shifts at each
coordinate as above and use them for all states and both steps.
Then
\begin{equation}\label{eq:template}
\begin{aligned}
 &H(X\given Y,K)+H(Y\given X,K)\\
 &\qquad -t_0\{H(X)+H(Y)\}\le\sum_i(T_X+T_Y),
\end{aligned}
\end{equation}
where $K=X\cap Y$ and the prices depend on $i$.
\end{theorem}
\begin{IEEEproof}
Fix an incoming $Y$ state $\sigma$ and site $i$. We claim that
\begin{equation}\label{eq:drift}
 \mathcal W_{X,i}+\E[\Phi_X\given\sigma]-\Phi_Y\le T_X .
\end{equation}
If $i\notin M_Y$, the first and last terms vanish. By
Lemma~\ref{lem:step} one bias is supported on the endpoints,
so \eqref{eq:inactive} gives the exact value $J_X$ for the
expected new potential.

If $i\in M_Y$, apply \eqref{eq:conjugate} to each product in
\eqref{eq:reward}. The result is
\begin{align*}
 &\mathcal W_{X,i}-\Phi_Y\\
 &\quad\le \tfrac12\{b_X^*(g_i^+)+b_X^*(g_i^-)\}-d_X .
\end{align*}
For the first half of the new potential, condition further on
the forward history. This fixes $z_U$, and the new middle event
has conditional probability $m_U$. Use the reverse history for
the second half. We obtain
\begin{align*}
 \E[\Phi_X\given\sigma]
 ={}&\tfrac12\E_U[m_U\{b_Y(z_U)+d_Y\}]\\
    &+\tfrac12\E_V[m_V\{b_Y(z_V)+d_Y\}].
\end{align*}
By \eqref{eq:next} the two bounds together give $A_X(U,V)$
for the actual laws at $\sigma$. Lemma~\ref{lem:step} puts
these laws in the supremum of \eqref{eq:pricesT}. This proves
\eqref{eq:drift}.

Average \eqref{eq:drift} under $\pi_Y$ and its counterpart
for a $Y$ step under $\pi_X$. By \eqref{eq:stationary} the
two expected changes at this same coordinate sum to
\[
 (\E_{\pi_X}\Phi_X-\E_{\pi_Y}\Phi_Y)
 +(\E_{\pi_Y}\Phi_Y-\E_{\pi_X}\Phi_X)=0 .
\]
Thus the two expected contributions sum to at most $T_X+T_Y$.
Sum over $i$ and apply Lemma~\ref{lem:transfer} to obtain
\eqref{eq:template}.
\end{IEEEproof}

\subsection{What the shape of a potential controls}
A linear potential can make both conjugate terms vanish. Set
$b_X(z)=b_Y(z)=z$ on $[0,1]$ with zero shifts. Since each
entropy average is at most one, $z=0$ maximizes $zg-b_X(z)$
and $zg-b_Y(z)$.
By~\eqref{eq:massupper},
\[
 m_U z_U=[m_U-t_0(1-U)]_+\le (1-U)[1-x-t_0]_+ .
\]
The same bound holds with $V$ in place of $U$. The inactive
price therefore dominates, giving $T_X=(1-x)[1-x-t_0]_+$
and the corresponding formula for $T_Y$.

A single breakpoint connects Theorem~\ref{thm:templates} to the
two-way transport bound \cite[Th.~7.2]{Transport}. That theorem
uses two input laws on each family. Suppose the two laws on
$\X$ coincide, and likewise on $\Y$. For its parameters
$t\in[0,1]$, $\lambda\ge0$, put $a=1/(1+2\lambda)$,
$\zeta=1-a$ and $t_0=at$. On $[0,1]$ take
\[
 b_X(z)=h(x)[z-\zeta]_+,\qquad b_Y(z)=h(y)[z-\zeta]_+ .
\]
For $0\le g\le h(x)$ the conjugate $b_X^*(g)$ is $\zeta g$.
The point $z=\zeta$ is a maximizer for every $g$ in this interval.
The transport fixed point supplies shifts for
which $T_X+T_Y$ equals $2a$ times the transport price at each
coordinate. Section \ref{sup:transport} of the \emph{Supplementary Proofs} derives
this identity. Scaling \eqref{eq:template} by $1/(2a)$ recovers
the transport inequality for these laws.

With several slopes, the maximizing argument of the conjugate
can increase with the entropy increment. Section~\ref{sec:certificate}
compares the prices at the corner that determines our bound.

\section{A criterion at one coordinate}\label{sec:criterion}
Return to independent uniform inputs on a recovering pair and the
weights in \eqref{eq:weights}. We choose the reading prices and
the two potentials at each pair of membership probabilities.

Let $\Law(a)$ denote the finitely supported probability laws on
$[0,1]$ of mean $a$. At one point $(x,y)$ fix the eight prices
in \eqref{eq:prices}, the same for all histories at this site.
For every $p,q\in[0,1]$ choose a feasible table \eqref{eq:table}.
Choose a bounded $F^+$ such that for all $p,q,u,v\in[0,1]$,
\begin{equation}\label{eq:majorant}
\begin{aligned}
 F^+(p,q)\ge{}&F_0(p,q,\theta(p,q);u,v)\\
              &+\beta\{h(p)+h(q)\} .
\end{aligned}
\end{equation}
For example, one can use $F$ from
\eqref{eq:nest} with $d=e=0$ plus the two weighted entropies.
Define the reading price
\begin{equation}\label{eq:reading}
\begin{aligned}
 \Read(x,y)&=C(x,y)+
 \sup_{\substack{\pi\in\Law(\bar p)\\ \nu\in\Law(\bar q)}}
 \E_{\pi\otimes\nu} F^+(p,q),\\
 &\qquad \bar p=x(1-y),\qquad\bar q=y(1-x).
\end{aligned}
\end{equation}
Here $p,q$ are independent draws from $\pi,\nu$.
For the template prices $T_X,T_Y$ in \eqref{eq:pricesT},
choose functions and shifts satisfying \eqref{eq:domain} and
\eqref{eq:shift} with the shape conditions of
Section~\ref{sec:transfer}. We suppress all these choices in the
price notation.

\begin{theorem}[Local criterion]\leavevmode\phantomsection\label{thm:criterion}%
Suppose that for every $0\le x\le y\le1$ there are choices as
above such that
\begin{equation}\label{eq:criterion}
 \frac{\Read(x,y)+(\chi/2)(T_X+T_Y)}{D}\le c .
\end{equation}
Then every nonempty recovering pair on $[n]$ satisfies $R\le cn$.
\end{theorem}
\begin{IEEEproof}
Assume first that choices are available on the full square.
Fix one order for the coupled readings. At each coordinate take
the choices for its actual $x,y$. For each pair of histories of
positive marginal probability, the word laws determine $p,q$.
Thus the rule for $\theta$ fixes all tables before any draw. Lemma~\ref{lem:cut} realizes
them simultaneously. Whatever posteriors the other tables induce,
\eqref{eq:majorant} applies. At each cut the independent biases
have means $\bar p,\bar q$ by \eqref{eq:means}. Proposition~\ref{prop:reading}
therefore bounds the bracket in \eqref{eq:master} by
$\sum_i\Read(x,y)$.

The template chain is fixed by the two word laws and the rule
for passing on the order. Every site uses this same chain, with
its own potential functions. By \eqref{eq:recover} the left
side of Theorem~\ref{thm:templates} is $\Tem$. Combining the two
bounds gives
\begin{equation}\label{eq:sum}
 DR\le\sum_i\big\{\Read(x,y)+(\chi/2)(T_X+T_Y)\big\}.
\end{equation}
Apply \eqref{eq:criterion} at each site and divide by $D>0$.

For $x>y$ use the data at $(y,x)$. Exchange the price triples,
the multipliers and the two sets of potential data. Use the
transpose of the table at $(q,p)$, so $\alpha,\delta$ exchange
places and $\gamma$ stays fixed. In \eqref{eq:F}, exchanging
$(p,u)$ with $(q,v)$ now restores the old expression. Thus
the old $F^+(q,p)$ is valid for the transposed data. In
\eqref{eq:nest} this amounts to replacing $d$ by $e-d$ and
keeping $e$ fixed.
The two means in \eqref{eq:reading} trade places, $C$ is unchanged
and $T_X,T_Y$ interchange. This extends \eqref{eq:criterion} to
the full square. We transposed only the local data. The words
keep their owners and their reading orders at every site.
\end{IEEEproof}

The separate suprema in \eqref{eq:reading} and \eqref{eq:pricesT}
enlarge the sets of admissible laws. Laws approaching these
suprema need not arise from any code, let alone from the same
code at every coordinate. What the two estimates still share is the point
$(x,y)$. We next control two sources of variation. For a fixed
point, the conditional probabilities vary with the histories.
Across the square even their means can vary.

\section{From histories to finite distributions}\label{sec:finite}
Consider one closed square of positive side length
\[
 \mathcal S=[x_0,x_1]\times[y_0,y_1]\subseteq[0,1]^2 .
\]
We call $x,y$ the input probabilities to distinguish them from
the conditional biases at a cut. We use four meshes, one each
for $p,q$ and one for each family in the template steps.
A mesh is a finite ordered set of knots in $[0,1]$ including
both endpoints. Each mesh has a gap between consecutive knots
that contains the entire range of the corresponding mean on
$\mathcal S$. For example, $\bar p$ ranges from $x_0(1-y_1)$
to $x_1(1-y_0)$. We may round these endpoints outward and
delete any knots strictly between them.

Two interpolations serve different purposes. First we round
each conditional bias, preserving its mean. Then, by allowing
the mean itself to vary across a gap, we obtain a polynomial
bound on the whole square. We use mean-preserving rounding as
in \cite[Sec.~4]{D1} and the raised entropy bounds and table
interpolation of \cite[Sec.~5.3, Lemma~7]{D2}. Here the rounding
must also respect the
hidden posteriors and the two successive template steps.

\subsection{Raising the entropy chord}
Between neighboring knots $a<b$ of a mesh $\mathcal G$, round
$z$ to $\widetilde z\in\{a,b\}$ with probabilities
\begin{equation}\label{eq:round}
 \frac{b-z}{b-a},\qquad\frac{z-a}{b-a},
\end{equation}
respectively. A knot stays fixed. The conditional mean is $z$.
Use independent randomness for different biases, so independent
biases remain independent.

An ordinary chord would underestimate $h$. To raise it, take
bounds $h^-(v)\le h(v)\le h^+(v)$ at each knot. On each gap
$[a,b]$ choose a reference $0<r<1$ and an allowance
\begin{equation}\label{eq:allow}
\begin{aligned}
 L_r(z)&=-z\log r-(1-z)\log(1-r),\\
 \epsilon_{ab}&\ge\max_{v\in\{a,b\}}\{L_r(v)-h^-(v)\}.
\end{aligned}
\end{equation}
At $v$ add the larger of the incident allowances, or the only
one at a boundary. With
\begin{equation}\label{eq:H}
 H_{\mathcal G}(v)=h^+(v)+\max_{[a,b]\ni v}\epsilon_{ab}
\end{equation}
the two endpoint values dominate the affine function $L_r$.
Consequently, throughout each gap,
\begin{equation}\label{eq:lift}
 h(z)\le L_r(z)\le\E[H_{\mathcal G}(\widetilde z)\given z].
\end{equation}
This argument also works at zero and one, where a derivative
bound for entropy would fail. A raised ordinate can exceed one.
Lowering it to one can put the interpolating line below $h$
between knots.

\subsection{Moving the mean to a gap endpoint}
Write $\omega_0(t)=1-t$, $\omega_1(t)=t$. For a table $D_{ij}$
indexed by $i,j\in\{0,1\}$, denote its bilinear interpolation by
\begin{equation}\label{eq:blend}
 \mathcal I_{t,w}(D_{ij})=
 \sum_{i,j=0}^1 \omega_i(t)\omega_j(w)D_{ij}.
\end{equation}

\begin{lemma}[Two-point tests]\leavevmode\phantomsection\label{lem:two}%
A probability law on a mesh is a mixture of laws with the same
mean supported on at most two knots. Suppose a functional of
two independent mesh laws is convex under mixtures in either
law with the other fixed, for means in two specified closed gaps.
The mixtures may combine laws with different means within a gap.
The functional is bounded above by the bilinear interpolation of its four
endpoint maxima over laws supported on at most two knots each.
The weights in \eqref{eq:blend} use the two relative mean positions
in their gaps.
\end{lemma}
\begin{IEEEproof}
For three positive atoms at $r<s<t$, add a multiple of
$(t-s,r-t,s-r)$ to their weights. This preserves total mass
and mean. In each direction stop when one weight first vanishes.
The original law is a mixture of the two resulting laws. Iterate
to reduce the support to at most two knots.

Write $\pi_m$ for the law of mean $m$ on two knots $v_0<v_1$.
Its weights are $(v_1-m)/(v_1-v_0)$ and $(m-v_0)/(v_1-v_0)$.
If $a<m<b$ in a gap $[a,b]$, then $v_0\le a<b\le v_1$.
The weights are affine in $m$, so
\[
 \pi_m=(1-t)\pi_a+t\pi_b,\qquad t=(m-a)/(b-a).
\]
At an endpoint use the support reduction there, including the
point mass. Convexity gives the bound first in one law and then
in the other. Even if the means coincide, the two endpoint
choices have product weights. Both mixed choices matter. For example,
$t(1-w)+w(1-t)$ is separately affine. It vanishes at $(0,0)$ and
$(1,1)$ but equals $1/2$ at the center.
\end{IEEEproof}

\subsection{Interpolating a coupling table}
Fix the eight prices on $\mathcal S$. Use meshes
$\mathcal G_P,\mathcal G_Q$ with gaps $[p_0,p_1],[q_0,q_1]$
containing the ranges of $\bar p,\bar q$. At each knot pair
choose a feasible $\theta$ and parameters $d,e$ as in
Lemma~\ref{lem:nested}. Use Lemma~\ref{lem:scalar} to obtain an
upper bound $F^\uparrow$ on \eqref{eq:nest}. Form a table
\begin{equation}\label{eq:grid}
\begin{aligned}
 B_{\rm grid}(p,q)\ge{}& F^\uparrow(p,q)\\
 &+\beta\{H_{\mathcal G_P}(p)+H_{\mathcal G_Q}(q)\}.
\end{aligned}
\end{equation}
For intermediate biases use the bilinear interpolants of
$\theta$ and $B_{\rm grid}$ within each mesh cell as the rule
$\theta(p,q)$ and the bound $F^+(p,q)$.

\begin{lemma}[Interpolation at a reading cut]\leavevmode\phantomsection\label{lem:readint}%
The interpolated tables are feasible and \eqref{eq:majorant}
holds. Let $D^P_{ij}$ bound the maximum expectation of
$B_{\rm grid}$ for independent laws on at most two knots each,
with means $p_i,q_j$. Then
\begin{equation}\label{eq:readint}
\begin{aligned}
 \Read(x,y)&\le C(x,y)+\mathcal I_{\xi,\eta}(D^P_{ij}),\\
 \xi&=\frac{\bar p-p_0}{p_1-p_0},\qquad
 \eta=\frac{\bar q-q_0}{q_1-q_0}.
\end{aligned}
\end{equation}
\end{lemma}
\begin{IEEEproof}
The entries in \eqref{eq:table} are affine in $(p,q,\theta)$.
The convex combination of the four tables therefore has the
correct margins and nonnegative entries.

Hold $u,v$ fixed. For fixed $f$ the perspective
$(M,z)\mapsto M J(z/M,f)$ is concave on $0\le z\le M$.
Indeed, the ratio in a mixture is the average of the ratios
weighted by their contributions to the total mass. Use concavity
of $J(\cdot,f)$ and multiply by that mass. Since $0\le J\le1$,
the extension by zero at the origin is continuous. In
\eqref{eq:F} all four perspectives occur with nonpositive
coefficients. The remaining terms are affine in $(p,q,\theta)$.
Hence $F_0$ is convex in these three variables for the fixed
posteriors.

Apply this convexity with the interpolation weights. At each
vertex use the bound uniform in $u,v$, and use \eqref{eq:lift}
for the two entropies. This proves \eqref{eq:majorant} also
between knots. Only the table and its certified cost have been
interpolated. In particular $d,e$ can be chosen independently
at each vertex.

The expectation of the interpolant is the expectation of
$B_{\rm grid}$ under the independently rounded laws. Their means
are unchanged. This last expectation is linear in either law
at fixed other law, so Lemma~\ref{lem:two} gives \eqref{eq:readint}.
\end{IEEEproof}

\subsection{Rounding the two template biases}
Use piecewise linear $b_X,b_Y$ with the same shapes throughout
$\mathcal S$, and require
\begin{equation}\label{eq:squaredomain}
 R_Y\ge r(x_0),\qquad R_X\ge r(y_0).
\end{equation}
Take $\mathcal G_X$ with gap $[x_0,x_1]$. Although $U,V$ in an
$X$ step both have mean $x$, Lemma~\ref{lem:two} requires testing
them at \emph{different} means as well. If $V$ has mean $x'$
in this gap, then for any $u$,
\[
 m_u=\E_V m(u,V)\le(1-u)(1-x').
\]
For $m_u>0$ this gives $z_u\le r(x')\le R_Y$ by monotonicity of
$r$. This uses only the mean of $V$. The bound on $z_v$ uses only
the mean of $U$. Thus the domain is valid for every mixed test,
including a zero conditional mass by our convention.

Fix shifts satisfying \eqref{eq:shift}. Write $b=b_Y+d_Y$ on
$[0,R_Y]$ and denote its affine pieces by $a_k+c_k z$.
Convexity makes $b$ their maximum there. Also
\begin{equation}\label{eq:signs}
 b(0)\ge0,\qquad c_k\ge0,\qquad a_k+c_k\ge0 .
\end{equation}
For the last sign, each line is nonnegative on its own piece
and reaches at least that value at 1 because $R_Y\le1$.
For $m>0$ and an argument in the domain, the successor cost is
\begin{equation}\label{eq:perspective}
\begin{aligned}
 \Psi_b(m,u)&=m\,b\left(\left[1-\frac{t_0(1-u)}m\right]_+\right)\\
 &=\max\big\{m b(0),\\
 &\qquad\max_k\{(a_k+c_k)m-c_k t_0(1-u)\}\big\}.
\end{aligned}
\end{equation}
If $1-t_0(1-u)/m<0$, the affine extensions there cannot
exceed $b(0)$. This accounts for the first branch. At $m=0$ define the product as zero, also
the value of the maximum. The right side is jointly convex in
$(m,u)$ and nondecreasing in $m$ by \eqref{eq:signs}.

\begin{lemma}[Rounding an active price]\leavevmode\phantomsection\label{lem:active}%
Replace $U,V$ in \eqref{eq:activeprice} by their independently
rounded values on $\mathcal G_X$, recompute the masses, and use
$H_{\mathcal G_X}$ in place of $h$. This gives an upper bound on
$A_X(U,V)$. The resulting functional is separately convex in
the two mesh laws for all means in $[x_0,x_1]$. The $Y$ version
uses a mesh $\mathcal G_Y$ with gap $[y_0,y_1]$.
\end{lemma}
\begin{IEEEproof}
Round $U$ first. Its conjugate term can only increase by
\eqref{eq:lift} and monotonicity of $b_X^*$. For the first
successor term the function being averaged is
\[
 u\longmapsto\Psi_b(\E_V m(u,V),u).
\]
It is convex because $m(u,v)$ is convex in $u$ and
\eqref{eq:perspective} is jointly convex and nondecreasing
in its first argument. Apply conditional Jensen's inequality
to \eqref{eq:round}. In the second successor term, hold $v$
fixed. Its mass $\E_U m(U,v)$ cannot decrease under rounding
by the same convexity of $m$. Use monotonicity of $\Psi_b$ in
that mass. Now round $V$, interchanging the two terms and using
the new law of $U$.

For fixed law of $V$ the first successor expectation is linear
in the law of $U$. The second is convex in that law since the
inner mass depends affinely on it. The conjugate of the entropy
average is convex in the law as well. Exchanging the two biases
proves the other convexity.
\end{IEEEproof}

The shift restriction in \eqref{eq:shift} has a concrete role.
Take both domains equal to $[0,1]$, $b_X=0$, $d_X=0$, $b_Y=1$
and \mbox{$d_Y=-2$}, so the shifted successor is $-1$. For constant
$U=V=1/2$, the common miss has mass zero. Round independently
to $\{0,1\}$, using the reference $1/2$ and both raised entropy
values equal to one. The conjugate terms stay fixed, but the
common mass increases to $1/4$. The active price would drop by
$1/4$, reversing the required inequality.

\section{Five polynomials on a closed square}\label{sec:polynomials}
Write a point of $\mathcal S$ in local coordinates $t,w\in[0,1]$,
\begin{equation}\label{eq:localxy}
 x=(1-t)x_0+tx_1,\qquad y=(1-w)y_0+wy_1 .
\end{equation}
On this square we will bound the reading price by one polynomial
and each template price by the larger of two polynomials. All
five are determined by finitely many upper bounds. We will
combine them in a common basis before taking a maximum over
the square.

\subsection{Reading and active template prices}
In \eqref{eq:C} replace each cost $L(s)$ by a fixed
rational upper bound. Each cost has a nonnegative multiplier.
The resulting $C^\uparrow$ is affine in each variable separately. By
Lemma~\ref{lem:readint},
\begin{equation}\label{eq:bread}
\begin{aligned}
 \Read(x,y)&\le P_{\rm read}(t,w),\\
 P_{\rm read}(t,w)&=C^\uparrow(x,y)+\mathcal I_{\xi,\eta}(D^P_{ij}).
\end{aligned}
\end{equation}
Each of $\xi$ and $\eta$ is also separately affine in $x,y$.
Thus $P_{\rm read}$ has degree at most two in each variable.

It is useful to vary the shifts while keeping the shapes of the
two potentials fixed. Choose shifts $d_X^{kl},d_Y^{kl}$ at the
four corners $(x_k,y_l)$ and put
\begin{equation}\label{eq:shifts}
 d_X=\mathcal I_{t,w}(d_X^{kl}),\qquad
 d_Y=\mathcal I_{t,w}(d_Y^{kl}).
\end{equation}
Checking \eqref{eq:shift} at all four corners guarantees it on
the square. We use these same shifts in the active and inactive
terms of both steps.

In Lemma~\ref{lem:active} we moved the biases to the mesh and
raised the entropy ordinates. Masses, expectations and shifts
in that functional are still exact. Only after reducing to
endpoint tests do we use the integer bounds of
Section~\ref{sec:certificate}.

For $i,j,k,l\in\{0,1\}$, let $A^X_{ij;kl}$ bound the largest
value of this functional over independent
laws on at most two knots each with means $x_i,x_j$, using
the shifts at $(x_k,y_l)$. Define $A^Y_{ij;kl}$ with means
$y_i,y_j$ and the same shift corner, exchanging the roles of
the two potentials. The mean indices and the shift indices
are separate.

\begin{lemma}[Active polynomials]\leavevmode\phantomsection\label{lem:polys}%
The following polynomials bound $\sup A_X$ and $\sup A_Y$ in
\eqref{eq:pricesT}, respectively.
\begin{equation}\label{eq:activepolys}
\begin{aligned}
 P_{X,\mathrm a}(t,w)
 &=\sum_{i,j,k,l}\omega_i(t)\omega_j(t)
             \omega_k(t)\omega_l(w)A^X_{ij;kl},\\
 P_{Y,\mathrm a}(t,w)
 &=\sum_{i,j,k,l}\omega_i(w)\omega_j(w)
             \omega_k(t)\omega_l(w)A^Y_{ij;kl}.
\end{aligned}
\end{equation}
\end{lemma}
\begin{IEEEproof}
At fixed rounded laws the shift contribution to the $X$ price
in \eqref{eq:activeprice} is exactly
\begin{equation}\label{eq:massshift}
 d_Y\,\E m(U,V)-d_X ,
\end{equation}
since $\E m_U=\E m_V=\E m(U,V)$. Hence the price is the
bilinear average of the four corner prices for these same laws.
At each shift corner apply Lemmas~\ref{lem:two} and
\ref{lem:active} to the two means. Both start at $x$.
Independent endpoint choices give the weights
$\omega_i(t)\omega_j(t)$, including $i\ne j$.
Multiplication by the shift weights gives the first line
of \eqref{eq:activepolys}, uniformly in the initial pair of
laws. For $Y$ the new shift is $d_X$, the old one is $d_Y$ and
both mean weights use $w$.
\end{IEEEproof}

\subsection{Inactive template prices}
For the unshifted part of $J_X$, use the affine pieces $a_k+c_k z$
of $b_Y$. The representation in \eqref{eq:perspective} gives
\begin{equation}\label{eq:chord}
\begin{aligned}
 &(1-x)^2 b_Y(r(x))=\max\big\{b_Y(0)(1-x)^2,\\
 &\quad \max_k\{(a_k+c_k)(1-x)^2-c_k t_0(1-x)\}\big\}.
\end{aligned}
\end{equation}
At $x=1$ both sides vanish. By \eqref{eq:signs} for the
unshifted function, the right side is a maximum of convex
quadratics, hence convex. Bound it by a chord with endpoint
upper bounds $J^X_i$ at $x_i$. The same construction gives
$J^Y_i$ at $y_i$. Keeping the shift terms exact, we obtain
\begin{equation}\label{eq:inactivepolys}
\begin{aligned}
 J_X\le P_{X,\mathrm o}(t,w)
 &=\sum_i\omega_i(t)J^X_i+(1-x)^2d_Y,\\
 J_Y\le P_{Y,\mathrm o}(t,w)
 &=\sum_i\omega_i(w)J^Y_i+(1-y)^2d_X .
\end{aligned}
\end{equation}
Here $\mathrm o$ stands for outside the middle. The shift may
have either sign because we used a chord only on the unshifted
term. Both $X$ polynomials have bidegree at most $(3,1)$, and
both $Y$ polynomials have bidegree at most $(1,3)$.

\subsection{From six endpoint choices to sixteen tests}
Demin \cite[Sec.~4.2]{D1} and the earlier transport calculation
\cite[Sec.~XII]{Transport} use quadratic Bernstein bounds.
Here the two mean choices and the shift in \eqref{eq:activepolys}
can give degree three in one variable. We use the cubic basis
\[
 B_a(t)=\binom3a t^a(1-t)^{3-a},\qquad 0\le a\le3 .
\]
Write $[P]_{ab}$ for the coefficient of $B_a(t)B_b(w)$ in a
polynomial $P$ of bidegree at most $(3,3)$. In the certificate of
Section~\ref{sec:certificate} the square endpoints, prices in
\eqref{eq:prices}, corner shifts and upper bounds are all
rational. We therefore compute the five sets of coefficients
by exact rational arithmetic.

Take six independent binary indices $i_1,i_2,i_3,j_1,j_2,j_3$,
where $\Prob(i_k=1)=t$ and $\Prob(j_k=1)=w$. For the $64$
possible tuples, evaluate the following quantities. Write
$\xi_{ij},\eta_{ij}$ for the parameters in \eqref{eq:readint}
at $(x_i,y_j)$. The reading value is
\begin{equation}\label{eq:tupleR}
 C^\uparrow(x_{i_1},y_{j_1})+
 \mathcal I_{\xi_{i_1j_1},\eta_{i_2j_2}}(D^P_{ij}).
\end{equation}
The inactive and active $X$ values are
\begin{equation}\label{eq:tupleX}
\begin{gathered}
 \frac{J^X_{i_1}+J^X_{i_2}}2+
 (1-x_{i_1})(1-x_{i_2})\,d_Y^{i_3j_1},\\
 A^X_{i_1i_2;i_3j_1},
\end{gathered}
\end{equation}
and the inactive and active $Y$ values are
\begin{equation}\label{eq:tupleY}
\begin{gathered}
 \frac{J^Y_{j_1}+J^Y_{j_2}}2+
 (1-y_{j_1})(1-y_{j_2})\,d_X^{i_1j_3},\\
 A^Y_{j_1j_2;i_1j_3}.
\end{gathered}
\end{equation}

Taking expectations gives the five polynomials in
\eqref{eq:bread}, \eqref{eq:inactivepolys} and \eqref{eq:activepolys}.
For example, the independent corner choices
in \eqref{eq:tupleR} give
$\E[\xi_{i_1j_1}\eta_{i_2j_2}]=\xi\eta$. One may reuse indices
in different summands by linearity. Within a product, reusing an
index can change the answer. At the center of the unit square,
$\bar p\bar q$ equals $1/16$. Reusing a corner would give
$x_i(1-y_j)y_j(1-x_i)=0$ for every choice of $i,j$.

Group tuples by $a=\sum_k i_k$ and $b=\sum_k j_k$. Each group
contains $\binom3a\binom3b$ tuples, all with the same polynomial
weight. Consequently the five arithmetic means within the group
are exactly the five coefficients $[P]_{ab}$. This argument
compares polynomials and does not condition on a group of positive
probability. It includes boundary points where some weights vanish.

Only now compare the two branches of each family. Define
\begin{equation}\label{eq:controls}
\begin{aligned}
 U^X_{ab}&=\max\{[P_{X,\mathrm o}]_{ab},[P_{X,\mathrm a}]_{ab}\},\\
 U^Y_{ab}&=\max\{[P_{Y,\mathrm o}]_{ab},[P_{Y,\mathrm a}]_{ab}\},\\
 \Gamma_{ab}&=\frac{[P_{\rm read}]_{ab}
          +(\chi/2)(U^X_{ab}+U^Y_{ab})}{D}.
\end{aligned}
\end{equation}

\begin{proposition}[Closed-square test]\leavevmode\phantomsection\label{prop:square}%
The left side of \eqref{eq:criterion} on $\mathcal S$ is at most
\begin{equation}\label{eq:hull}
 \sum_{a,b=0}^3 B_a(t) B_b(w)\Gamma_{ab}
 \le\max_{0\le a,b\le3}\Gamma_{ab}.
\end{equation}
\end{proposition}
\begin{IEEEproof}
The nonnegative basis weights sum to one. The polynomial with
coefficients $U^X_{ab}$ dominates each of the two $X$ polynomials
and hence their pointwise maximum. Apply the same argument for
$Y$, then use \eqref{eq:bread}, \eqref{eq:activepolys} and
\eqref{eq:inactivepolys} with the common weights.
\end{IEEEproof}

The $\Gamma_{ab}$ are coefficients of a common upper polynomial.
Their maximum need not equal the maximum of that polynomial,
and neither implies that a code attains the corresponding bound.

\section{The finite certificate and the product bound}\label{sec:certificate}
The certificate gives a collection of closed squares and a set
of choices on each one. The choices need not agree on a shared
edge. Either square supplies all the local data required at a
point of the edge by Theorem~\ref{thm:criterion}.

\subsection{What to verify on one square}
The verification package supplies the square records, the
discrete choices and a table of rational controls for comparison.
We describe the inequalities to check. The \emph{Supplementary
Proofs} give the integer algorithms.

Use the integer scales
\begin{equation}\label{eq:scales}
 G=2^{15},\qquad S=2^{23},\qquad \Delta=10^{12}
\end{equation}
for probability knots, rounded costs and reported rates,
respectively. We combine the resulting bounds as exact rationals.
A digit $2i+j$ in a square address selects half $i$ of the
current $x$ interval and half $j$ of the $y$ interval, starting
with the unit square. The lower half has index zero. Both halves
are closed. Each record specifies the eight prices, two piecewise
linear potentials and a claimed upper bound on the rate for
that square. The remaining inputs include four meshes, interior
references for logarithmic bounds, triples $(\theta,d,e)$ at the
reading knots and the shifts at the four corners. For both
calculations below, cover all pairs of independent laws, each
supported on at most two mesh knots with mean at a gap endpoint.

\emph{Reading calculation.}
Check the gaps and the table margins, including nonnegativity,
and require $e\ge0$. Enclose each $-\log(k/G)$, $1\le k\le G$,
between two rationals by a series with a bounded tail. Use the
upper endpoints for the costs $L(s)$ and the lower entropy bound
when subtracting $M h(z/M)$ in \eqref{eq:scalar}. Evaluate the
inner and then the outer envelopes of \eqref{eq:nest}, rounding
up at each cost estimate. Add the raised entropies in
\eqref{eq:grid}. For each mean pair, fix a law on the first mesh.
Average each column over that law. Then maximize the average
over laws on the second mesh. Round both averages upward
as in Section \ref{nav:readmeans} of the \emph{Supplementary Proofs}.
Maximizing over the first law gives the entries $D^P_{ij}$.

\emph{Template calculation.}
Check the domains in \eqref{eq:squaredomain}, the ordinates
and first differences of the potentials, and the corner shifts
in \eqref{eq:shift}. For each pair of laws, bound the conjugates
at the raised entropy means. For the unshifted
perspectives in \eqref{eq:activeprice}, round the mass up and
the subtracted threshold $t_0(1-u)$ down, capping the argument
at the domain endpoint. This upper bound follows from
\eqref{eq:perspective} and monotonicity of the potential.
Use the same procedure on the unshifted inactive terms.

The sign of the remaining mass correction matters. In an $X$
step write $m_*=\E m(U,V)$ and $v=S d_Y$ at a shift corner.
The common mass is computed by rounding $S m_u$ up for each
$u$, then rounding its average up again. Call the result $M_*$.
The first error stays below one under averaging, so
\begin{equation}\label{eq:twoloss}
 0\le M_*-S m_*<2.
\end{equation}
To reuse work at four shift corners, group the pairs of laws
by their rounded mass $M_*$ in intervals of width $2048$.
In each occupied interval $[L,L+2048)$ keep the largest
unshifted score. Since
$L-2<S m_*<L+2048$, an upper bound on $v m_*$ in cost units is
\begin{equation}\label{eq:bucket}
 \begin{cases}
  \ceil{v(L+2048)/S},&v\ge0,\\
  \ceil{v(L-2)/S},&v<0 .
 \end{cases}
\end{equation}
Add this to the retained score and subtract $S d_X$ as in
\eqref{eq:massshift}. Taking the largest result over all
occupied intervals gives an upper bound even when the score
and the mass endpoint come from different choices. Exchange
$X,Y$ for the reverse step. The inactive shift in
\eqref{eq:inactivepolys} keeps its exact square factor.

\emph{Coefficient calculation.}
These rational prices specify all five polynomials. Evaluate
each at the sixteen points with both coordinates in
$\{0,1/3,2/3,1\}$ in the local variables $t,w$. Solve for its
cubic Bernstein coefficients first along each row and then
along each column. Four values determine a polynomial of
degree at most three, so this exact interpolation recovers
the same coefficients as the tuple averages of
Section~\ref{sec:polynomials}. Take the maxima in
\eqref{eq:controls} and compare all sixteen rational controls
before rounding any rate.

\subsection{Coverage and maximum}
\begin{proposition}[Finite calculation]\leavevmode\phantomsection\label{prop:certificate}%
The $396$ squares cover $0\le x\le y\le1$. Of their $6336$
controls, only $(a,b)=(0,3)$ in square \texttt{12202} attains
the maximum
\begin{equation}\label{eq:exact}
 \Gamma_*=\frac{34033789951}{32212254720}.
\end{equation}
\end{proposition}
\begin{IEEEproof}[Computer-assisted proof]
The deepest address has eight digits. Reflect the $382$ squares
strictly above the diagonal in their interiors, retaining the
$14$ diagonal squares just once. Count how many of the resulting
$778$ squares contain each open cell of the $256$ by $256$
grid. All $65\,536$ counts are one. The edges of every square
are grid lines, and each square includes the closures of the
cells it covers. This proves coverage, including the boundary.
Every point strictly above the diagonal belongs to an original
square, and the diagonal follows by closedness.

The fixed calculation checks $2\,317\,438$ reading node pairs,
$3\,003\,013\,224$ pairs of reading laws and $1\,901\,465\,171$
unordered pairs of template laws. One order suffices by symmetry
of the exact template price (Section \ref{nav:pairshift} of the
\emph{Supplementary Proofs}). The resulting
$\ceil{\Delta\max_{a,b}\Gamma_{ab}}$ on each square equals the
recorded integer. Direct comparison of all the fractions gives
\eqref{eq:exact}. At $(2,3)$ in \texttt{031010}
the next largest control is
\[
 \frac{16727715075335731}{15832580892917760}.
\]
The exact rounding error is
\begin{equation}\label{eq:roundrho}
 0<\rho-\Gamma_*=\frac{1168093}{1572864000000000000}
      <\Delta^{-1}.
\end{equation}
Thus $\rho=\ceil{\Delta\Gamma_*}/\Delta$.
\end{IEEEproof}

\begin{IEEEproof}[Proof of Theorem~\ref{thm:main}]
Propositions~\ref{prop:square} and \ref{prop:certificate}
give \eqref{eq:criterion} with $c=\rho$. For nonempty families
and $n>0$, Theorem~\ref{thm:criterion} yields $R\le\rho n$.
Exponentiate \eqref{eq:R}. To obtain the strict bound, use
\begin{equation}\label{eq:strict}
\begin{gathered}
 \frac{264137}{250000}-\rho=\frac{103963}{10^{12}}>0,\\
 2^{264137}\cdot20000^{250000}<41599^{250000}.
\end{gathered}
\end{equation}
The second comparison uses integer powers by repeated squaring.
Take the positive $250000$th root in the second line and use
the first to get $2^\rho<2^{264137/250000}<41599/20000=2.07995$.
The inequality stays strict upon raising both sides to $n$.
An empty family gives product zero, and in dimension zero
each family has size at most one.
\end{IEEEproof}

The comparison of the large powers also has a short verification. Put
\begin{equation}\label{eq:short}
\begin{aligned}
 S_m(z)&=2\sum_{k=0}^{m-1}\frac{z^{2k+1}}{2k+1},\\
 E_m(z)&=\frac{2z^{2m+1}}{(2m+1)(1-z^2)} .
\end{aligned}
\end{equation}
Integrating the geometric series for $2/(1-z^2)$ and bounding
all omitted denominators by the first gives, for $0\le z<1$,
\[
 S_m(z)\le\ln\frac{1+z}{1-z}\le S_m(z)+E_m(z).
\]
Clearing denominators verifies
\begin{equation}\label{eq:small}
 S_3\left(\frac{1599}{81599}\right)>
 \frac{14137}{250000}\{S_6(1/3)+E_6(1/3)\}.
\end{equation}
The left side bounds $\ln(41599/40000)$ from below and the
braces bound $\ln 2$ from above. This proves the second line
of \eqref{eq:strict}.

The search used the acceptance threshold $1.05655$, for which
$2^{105655}\cdot25^{100000}<52^{100000}$ gives the intermediate
base $2.08$. The sharper comparison uses the recomputed maximum
and \eqref{eq:roundrho}. For scale, $2^\rho\approx
2.079948627861242$.

\subsection{Where the two estimates meet}
Square \texttt{12202} is
$[13/32,14/32]\times[16/32,17/32]$. Its control $(0,3)$
comes from just one tuple, with all three $x$ choices low and
all three $y$ choices high. At $(x,y)=(13/32,17/32)$, the two
reading means are the lower $p$ and upper $q$ gap endpoints.
Thus the interpolation in \eqref{eq:bread} adds precisely
$D^P_{01}=27116044/S$ to $C^\uparrow$.
Table~\ref{tab:corner} gives all five coefficients with a
common denominator $N_*=102400S$.

\begin{table}[!t]
\caption{Coefficients at $(0,3)$ in square 12202,
multiplied by $N_*$. The larger coefficient in each template row is the inactive one.}
\label{tab:corner}
\centering
\begin{tabular}{@{}lrr@{}}
\toprule
Reading & $N_* C^\uparrow$ & $N_*[P_{\rm read}]_{03}$\\
 & $822301988373$ & $3598984893973$\\
\midrule
Template & Inactive & Active\\
$X$ & $213348067200$ & $213348044800$\\
$Y$ & $122178372800$ & $122178355200$\\
\bottomrule
\end{tabular}
\end{table}

The inactive numerators exceed the active ones by $22400$
and $17600$. Use the larger of each pair in
\eqref{eq:controls} with $\chi/2=7/4$ and $D=369/80$ to get
\eqref{eq:exact}. At this corner $B_0(0)B_3(1)=1$.
The upper polynomial in \eqref{eq:hull} therefore attains
$\Gamma_*$ there. This is a property of the polynomial for
this square. At the same point, square \texttt{12203} gives
a control below $1.054$ at index $(0,0)$. Changing the choice only
on the boundary cannot reduce the supremum, since the first
polynomial approaches $\Gamma_*$ from the interior. Neither
calculation implies that a code attains the bound.

\emph{Effect of the potential.}
At $(13/32,17/32)$ fix the weights in \eqref{eq:weights} and
the reading data of square \texttt{12202}, namely the eight
prices in \eqref{eq:prices} and the integer knot table with
its interpolation rule. The linear choice $b_X(z)=b_Y(z)=z$
with zero shifts gives a template sum of $6101/12800$ and a
normalized cost above $1.089$.

Now allow the two transport functions of
Section~\ref{sec:transfer} to have separate breakpoints
$\zeta_X,\zeta_Y\in[0,1]$. Thus
\[
 b_X(z)=h(x)[z-\zeta_X]_+,\qquad
 b_Y(z)=h(y)[z-\zeta_Y]_+ .
\]
For all admissible shifts and domain lengths, two tests in
\eqref{eq:activeprice} and the inactive prices give
$T_X+T_Y>0.39109$. With the integer knot table held fixed, the
normalized cost exceeds $1.05670$ even if we omit the ceilings
on both successive reading averages and use the exact code cost
$C$ in place of $C^\uparrow$. See Sections
\ref{nav:strictcorner} and \ref{nav:roundprice} of the \emph{Supplementary Proofs}.

The certified potentials have ten segments each and give
\[
 T_X+T_Y\le\frac{209704025}{536870912}<0.39061 .
\]
The three-use code in Section~I-B achieves a zero-error sum
rate of $(\log_2 9)/3$ when each receiver knows the other
sender's input. This rate lies between our certified upper
bound without that information and the normalized local cost of every
one-breakpoint pair considered above. Indeed,
\[
 \rho=1.056547896037 < (\log_2 9)/3 < 1.05670 .
\]
The first inequality follows from \eqref{eq:strict} and
$2.07995^3<9$, and the second from $9^{10000}<2^{31701}$.
It remains open whether other single slopes or the full
set of eighteen weighted laws in \cite{Transport} could improve
the bound.

\emph{Order of maximization.}
This square also illustrates two ways to lose precision.
At index $(0,2)$, three tuples contribute to each coefficient.
The inactive branch has the larger average in both families,
but the active $Y$ branch is larger on one tuple. Taking maxima
\emph{before} averaging would raise the control from
\[
 \frac{509520283323931}{482584672862208}
 \quad\text{to}\quad
 \frac{509938629191171}{482584672862208}.
\]
The latter exceeds $1.05655$, so this alternative test would
fail on the same data. Section \ref{sup:corner} of the \emph{Supplementary Proofs}
gives the three differences and a nine-tuple example.
For a second comparison put
\[
 P_T=\max(P_{X,\mathrm o},P_{X,\mathrm a})
     +\max(P_{Y,\mathrm o},P_{Y,\mathrm a}).
\]
For these fixed polynomials,
\begin{equation}\label{eq:loss}
\begin{aligned}
 &\frac{P_{\rm read}(1,1)+(\chi/2)P_T(0,0)}{D}\\
 &\qquad =\frac{122996008275533}{114901112586240}>1.07 .
\end{aligned}
\end{equation}
Hence even on this small square the sum of the separate suprema
would exceed our rate bound. The reading and template estimates
must meet at the same input probabilities for this calculation.

\subsection{Reproducing the calculation}
Zenodo has reserved DOI
\mbox{\href{https://doi.org/10.5281/zenodo.25625744}{10.5281/zenodo.25625744}} for the verification
software and certificate. At submission, the deposit was
awaiting public release.

The verification package includes two guides.
\mbox{\texttt{README.md}} lists dependencies and commands.
\mbox{\texttt{PARAMETERS.md}} relates the code to the proof.
With NumPy and Numba installed, run
\mbox{\texttt{python -B verify.py}}. This checks the cover,
validates the integer choices exported from an endpoint
calculation and recomputes the costs on all $396$ squares
without a floating-point optimizer. Three runs on the system
described in the guide gave a median time of $78.5$ seconds.

The option \code{--plain} performs the same check with unbounded
integers in the inner loops. The option \code{--quick} verifies
the cover and reference table but recomputes costs on just four
squares. To check Table~\ref{tab:corner} with the
standard library, run
\mbox{\texttt{python -B -S verify.py -{}-examples}}.
This option and \code{--quick} use the supplied control table
for the global maximum.

With \code{--all} the program also calculates the prices from
the square records by two other routes. Both use the same
floating-point routine to suggest $(\theta,d,e)$, then project
the suggestions to feasible integers. They also use floating
point to propose meshes and references. One groups the $64$ endpoint tuples.
The other works in the power basis. They agree with the fixed
calculation on all $31\,680$ rational coefficients and $6336$
controls. A check of the threshold alone could miss changes
in any of the smaller entries. The three calculations share
the square records and the analytic reduction. The proof uses
only the feasibility of the choices and the bounds they give.

\section{Conclusion}\label{sec:conclusion}
The zero-error sum capacity of the AND--OR interference
channel is at least one bit and at most $1.056547896037$ bits
per use. Both entropy estimates read one word forward and the
other backward, for different reasons. For two coupled
differences, the unread segments
become independent given the strict histories and the two
current bits. We use this fact to account for information
revealed by replacing a partner. Coupling two copies of the same input
retains an order in which to measure the uncertainty left after
a projection. The latter estimate, Theorem~\ref{thm:templates},
requires only cancellation. Full recovery identifies that
uncertainty with the conditional entropy given a difference
and allows the replacement codes.

The local criterion retains the two input probabilities but
allows the laws of the conditional biases to vary separately
in the two estimates. A code constrains these laws through
the same two families. It remains open whether using more of
this dependence can close the gap to one bit per use.

\newpage
\section*{Acknowledgment}\phantomsection\addcontentsline{toc}{section}{Acknowledgment}
The author independently chose to investigate Simonyi's sandglass
conjecture. With the assistance of OpenAI Codex, the author
developed the overall research strategy. As the investigation
progressed, the author formulated working conjectures, proposed
additional constraints, and refined the research strategy in light
of intermediate results.

The author used Codex as a research aid in developing and checking
the mathematical arguments and examples presented in
Sections~\ref{sec:inputs}--\ref{sec:certificate} of this article
and Sections S1--S8 of the \emph{Supplementary Proofs}. Codex also
assisted in constructing and verifying the numerical certificate
and in designing the verification software.

The author independently checked all mathematical derivations and
proofs in both texts by hand and reran the computational
verification programs. The author takes full responsibility for
the correctness and content of this article and its supplementary
materials.

\onecolumn
\setcounter{section}{0}
\setcounter{equation}{0}
\setcounter{table}{0}
\renewcommand{\thesection}{S\arabic{section}}
\renewcommand{\theequation}{S\arabic{equation}}
\renewcommand{\thetable}{S\arabic{table}}
\renewcommand{\theHsection}{supp.\arabic{section}}
\renewcommand{\theHequation}{supp.\arabic{equation}}
\renewcommand{\theHtable}{supp.\arabic{table}}
\newcommand{\artref}[1]{\ref{#1}}
\newcommand{\articleeq}[1]{\eqref{#1}}
\pdfbookmark[0]{Supplementary Proofs}{supstart}
\begin{center}
{\LARGE Supplementary Proofs\par}
\end{center}
\large
\noindent
Section~\ref{sup:memory} works out the dependence between two
successive template steps in Section~\artref{sec:transfer} of the
article. Sections~\ref{sup:data}--\ref{sup:checks} supply the proof details for
Proposition~\artref{prop:certificate}. Sections~\ref{sup:data}--\ref{sup:templates}
derive the integer bounds on the five polynomials.
Section~\ref{sup:range} checks the ranges of the intermediate
integers. Section~\ref{sup:corner} follows the calculation on the
square that determines the exponent, and Section~\ref{sup:checks}
compares three ways of verifying it on the full cover.
Section~\ref{sup:transport} relates the template bound to two-way
transport and gives a strict comparison at one corner of
square \texttt{12202}.
References beginning with S refer to this supplement. Other
numbers and the notation refer to the article. Logarithms are
binary unless written $\ln$.
\section{Dependence across two template steps}\label{sup:memory}
Here we calculate the two products in \articleeq{eq:reward}.
Even after conditioning on the site being active, multiplying
the two means in either direction gives too small a value.
The calculation uses only four coordinates and can be checked
by hand.

Let $12$ denote $\{1,2\}$ and let $3142$ as an order denote
$(3,1,4,2)$. Take independent uniform inputs from
$\X=\{12,3\}$ and $\Y=\{23,4,134\}$.
The entries below give the two differences in order.
\[
\begin{array}{c|ccc}
 &23&4&134\\ \hline
12&(1,3)&(12,4)&(2,34)\\
3&(\varnothing,2)&(3,4)&(\varnothing,14)
\end{array}
\]
The first component determines the row and the second the column.
In a stationary pair of state laws as in \articleeq{eq:stationary},
consider a $Y$ step followed by an $X$ step. Let $O$ be the stored
order of the intervening $Y$ state and $A=\{1\in M_Y\}$. Use
$t_0=9/100$ and write
\[
 h_0=1-\frac{t_0}{1-1/3}=\frac{173}{200},\qquad
 l_0=1-3t_0=\frac{73}{100}.
\]
These are the high and low values of each factor on $A$.

\subsection{One exceptional order}
The two possible $X$ words differ at sites $1,2,3$. At each
site, at least one of the two strict histories fixes its current
bit, whatever the order. This is immediate at site 4, and at any
other site at least one of the remaining distinguishing sites
lies on one side of the cut. Consequently every local coupling
table is the product table. Multiplying them by the cut lemma
shows that $X^+,X^-$ are independent uniform words conditional on
any incoming state.

The order $O$ therefore starts with $12$ with probability $1/2$
and otherwise starts with $3$. To start with $31$ it needs
$X^-=X^+=3$ in the preceding state. Indeed, if $X^-=3$ and
$X^+=12$, the common miss 4 would come next. For $X^-=X^+=3$,
the positions $1,2,4$ inherit their order. For 1 to come first
among them, the reverse word in the still earlier $Y$ state
must be $134$, since $23$ or $4$ would put $2$ or $4$ first.
This choice gives the $X$ order $1342$. Thus the only possible
order starting with $31$ is $3142$, and
\begin{equation}\label{sup:exceptions}
 \Prob(O=3142)=\tfrac13\cdot\tfrac14=\tfrac1{12}.
\end{equation}

In a word of $\Y$, sites $2,4$ are complementary. Site 3 is
determined by $1,2$, and site 1 by site 3 together with either
2 or 4. At each of the cuts $2,4$, one history thus fixes the
current bit. At site 3 either the reverse history includes
$1,2$ or the forward history starts with $12$. At site 1 both
biases can be nontrivial only for $3142$. The same product
argument gives independent uniform $Y$ words in every other
order of positive probability. On $A$ both factors are then
$h_0$ by \articleeq{eq:inactive}.

For $3142$ at site 1 the forward history contains site 3 and
the reverse history contains $2,4$. Each bias is zero with
probability $1/3$ and $1/2$ with probability $2/3$. The two
histories are independent. With both biases equal to $1/2$,
the least overlap forces opposite bits. In the forward
direction the two possible words in this case are $23,134$,
and in reverse they are $4,134$. Thus the four entries on
these rows and columns have masses $0,2/9,2/9,0$, in row
order. The marginal and history masses give the full table
\begin{equation}\label{sup:pairtable}
\left(\Prob(Y^+=a,Y^-=b\given O=3142)\right)_{a,b\in\Y}
=\frac19\begin{pmatrix}1&0&2\\1&1&1\\1&2&0\end{pmatrix}
\end{equation}
in order $23,4,134$. Here the conditional masses in
\articleeq{eq:factors} are $m_0=2/3$ and $m_{1/2}=1/6$,
giving $h_0,l_0$ respectively. The upper left two by two block
is $A$, so
\[
 \Prob(A)=\tfrac{11}{12}\tfrac49+\tfrac1{12}\tfrac39=\tfrac{47}{108}.
\]
On $A$ the forward factor is low only for the pair $(23,23)$
in this order. The next order is $2314$, so $g_1^+=0$.
The reverse factor is low only for $(4,4)$ in this order.
The next order is $4312$, so $g_1^-=0$. Each low event has
mass $1/108$.

\subsection{Counting the entropy increments}
In the next $X$ step the increment at 1 is one bit if 1 is
the first of $1,2,3$ in the direction of reading, and zero
otherwise. To count the reverse case we need
$p=\Prob(2\text{ precedes }1\text{ in }O)$.
The next $Y$ order has this property only if both intervening
$X$ words are $3$ and the $X$ order already has 2 before 1.
By the three-block rule the latter property occurs exactly
in the following disjoint cases.
\begin{itemize}
\item $Y^-=23$, of probability $1/3$.
\item $(Y^+,Y^-)=(134,4)$, of probability
$(11/12)(1/9)+(1/12)(2/9)=13/108$.
\item $(Y^+,Y^-)=(4,4)$ with $2$ before $1$ in $O$, of
probability $p/9$ because this pair has probability $1/9$ in
every possible order.
\end{itemize}
Stationarity gives $p=(1/3+13/108+p/9)/4$, hence $p=7/60$.

On $A$, the forward increment equals one for $(23,4)$ or for
$(4,4)$ with $O$ starting with $12$. The reverse increment
equals one for $(23,23)$ or $(4,23)$, and also for $(4,4)$
with 2 preceding 1 in $O$. Their unconditional masses are
\[
 \Prob(A,g_1^+=1)=\frac{11}{108}+\frac1{18}=\frac{17}{108},
 \qquad
 \Prob(A,g_1^-=1)=\frac29+\frac p9=\frac{127}{540}.
\]
For either sign, $\E[\ell_\pm\given A]=h_0-(h_0-l_0)/47$ but
$\ell_\pm g_1^\pm=h_0 g_1^\pm$ on $A$. Therefore
\begin{equation}\label{sup:dep}
 \E_{\pi_Y}\mathcal W_{X,1}=\frac{9169}{54000},\qquad
 \frac{\Prob(A)}2\sum_{j\in\{+,-\}}\E[\ell_j\given A]\E[g_1^j\given A]
 =\frac{53689}{317250}.
\end{equation}
The difference $53/94000$ measures the loss at this one site
from factoring the conditional means. The verification package
also solves for the distribution of the orders by rational
linear equations and checks both full state balances.

\section{From integer choices to entropy bounds}\label{sup:data}
The rate calculation starts from two files in the \code{data}
directory. Each line in \code{cover-b.jsonl} specifies an address,
parameters for the square and a rate ceiling in units of
$1/\Delta$. The matching record in \mbox{\texttt{choices.jsonl.xz}}
fixes the meshes, reference points, coupling and envelope parameters,
and corner shifts. The resulting five polynomials are computed
without consulting \code{controls.csv}, which lists the rational
controls for comparison. The primary check takes the discrete choices as given.
The parameter guide in the verification package gives the file
format and the functions implementing the formulas below.

Use $G=32768$, $S=8388608$ and $\Delta=10^{12}$ as in
\articleeq{eq:scales}. An integer on scale $S$ represents the
integer divided by $S$. For any integer $n$ and positive integer
$d$ we use
\[
 \ceil{n/d}=-\floor{-n/d}=\floor{(n+d-1)/d}.
\]
In particular, floor division for negative inputs rounds toward
$-\infty$.

\subsection{Four meshes}
The square endpoints have integer numerators $Gx_i,Gy_j$ since
the depth is at most eight. The reading gaps have endpoints
\begin{equation}\label{sup:gaps}
\begin{aligned}
 Gp_0&=\floor{Gx_0(1-y_1)},& Gp_1&=\ceil{Gx_1(1-y_0)},\\
 Gq_0&=\floor{Gy_0(1-x_1)},& Gq_1&=\ceil{Gy_1(1-x_0)}.
\end{aligned}
\end{equation}
These enclose the ranges in \articleeq{eq:density}. The two
template gaps are $[x_0,x_1]$ and $[y_0,y_1]$. In each of the
four integer lists we check strict increase from 0 to $G$, a
length of at most $1027$ and adjacency of the two required
endpoints. These are the mesh properties used in the proof.

For the additional calculations, the square record gives a
mesh parameter $N$ in $[4,1024]$ for each type of estimate.
Propose the nearest integers to
$G\sin^2(k\pi/(2N))$ for $0\le k\le N$. This places more knots
near 0 and 1, where entropy varies rapidly. Keep proposed knots
strictly outside the closed gap, insert the two endpoints,
sort and remove duplicates. The primary check reads the resulting
integer lists directly.

At mean $m/G$ with $m$ a gap endpoint, enumerate the point mass
and, for every pair of knot numerators $i<m<j$, the law $\nu$ with masses
\begin{equation}\label{sup:laws}
 \nu(\{i/G\})=\frac{j-m}{j-i},\qquad
 \nu(\{j/G\})=\frac{m-i}{j-i}.
\end{equation}
A point mass uses numerator weights $1,0$ at the same knot.
The weight sum in every case is between 1 and $G$.
Lemma~\artref{lem:two} explains why these lists suffice.

\subsection{Directed logarithms}
For $1\le k\le G$, construct integers satisfying
\begin{equation}\label{sup:logs}
 0\le L_k^-\le -S\log(k/G)\le L_k^+=L_k^-+1\le16S .
\end{equation}
Set $L_0^-=L_0^+=0$ exclusively for products of mass zero.
To enclose $-\ln(1-t)$ for $0\le t\le1/2$ with $Gt$ integral,
start with $T_0=2^{128}$ and compute
\[
 T_i=\floor{tT_{i-1}},\quad
 A(t)=\sum_{i=1}^{128}\floor{T_i/i}.
\]
The recurrence loses less than two units in $T_i$ relative to
$2^{128}t^i$ since the preceding error is at most halved at
each step. Each summand therefore loses less than three units.
The omitted tail on this scale is at most
$2^{128}t^{129}/(129(1-t))<1$. This proves
\begin{equation}\label{sup:logrec}
 A(t)\le -2^{128}\ln(1-t)\le A(t)+385 .
\end{equation}

For $j=\floor{\log k}$, found from the bit length, take
$t=1-k/2^{j+1}$. When $k$ is a power of two take
$L_k^-=(15-j)S$ directly. Otherwise $Gt$ is integral since
$j\le14$, and $-\log(k/G)=14-j-\log(1-t)$.
The two integers
\[
 \left\lfloor\frac{S A(t)}{A(1/2)+385}\right\rfloor,\qquad
 \left\lfloor\frac{S(A(t)+385)}{A(1/2)}\right\rfloor
\]
agree for every such $k$, as checked by the program. Add
$(14-j)S$ to their common value to obtain $L_k^-$.
All operations in this enclosure use arbitrary-precision integers.

\subsection{Raised chords and binary costs}
At knot $k/G$ set
\begin{equation}\label{sup:hpm}
\begin{aligned}
 h_k^-&=\floor{\{kL_k^-+(G-k)L_{G-k}^-\}/G},\\
 h_k^+&=\ceil{\{kL_k^++(G-k)L_{G-k}^+\}/G}.
\end{aligned}
\end{equation}
For each interval with integer ends $a,b$, use its interior
reference $l/G$ with $1\le l<G$. Here and below, interior means
strictly between 0 and 1. It need not lie in the interval being
bounded. Define
\begin{equation}\label{sup:raise}
 T_{kl}=\ceil{\{k L_l^++(G-k)L_{G-l}^+\}/G},\qquad
 E_{ab}=\max(0,T_{al}-h_a^-,T_{bl}-h_b^-).
\end{equation}
Add to $h_k^+$ the largest $E_{ab}$ over intervals incident
to $k$. Denote this sum by $H_k$, using the mesh at hand.
Then $H_k/S$ satisfies \articleeq{eq:H}--\articleeq{eq:lift}
because $T_{kl}/S$ bounds the cross entropy at $k/G$ from above.
In particular the correction is based on a lower bound
on entropy at each endpoint, although we add it to the upper
bound. In \eqref{sup:hpm} we use $h_0^+=h_G^+=1$ in integer
units, since $L_G^+=1$. Keep the lifted numerators $H_k$ even
when they exceed $S$. They bound a chord across an interval.
For example, on the first reading mesh of \texttt{000}, adjacent
knots $14409/G$ and $16384/G$ have numerators $8322558$ and
$8410699$. Truncating the second to $S$ would give the midpoint
value $8355583/S<h(30793/65536)$. This follows from
\articleeq{eq:short} with six terms for each of the two negative
logarithms in the entropy and an upper bound for $\ln 2$.

For any of the six prices $s$ in \articleeq{eq:prices} before
the multipliers, and its own reference $l/G$, take
\begin{equation}\label{sup:length}
  S L(s)\le \max(L_{G-l}^+,L_l^+-S s).
\end{equation}
Indeed, $-\log(1-u)$ is increasing and $-\log u-s$ decreasing
on $(0,1)$. Their maximum is smallest where they agree, at
$u=1/(1+2^s)$, and there it equals $L(s)$. Any allowed
reference supplies an upper bound. Use \eqref{sup:length} in
\articleeq{eq:C} to obtain $C^\uparrow$, keeping both
multipliers exact.

\section{Reading prices on the mesh}\label{sup:read}
We give integer versions of the four maximizations in
\articleeq{eq:nest}. To display the scales, use a prime for a
price numerator on scale $S$, so $s'_i=S s_i$, and likewise for
$B_i,A_i,\lambda_i,d,e$. The eight price numerators of
\articleeq{eq:prices} have magnitude at most $24S$. Replace
$S k_i$ by
\[
 K_i=\ceil{(73B'_i+27A'_i)/100},\qquad i=1,2.
\]
Both slopes enter with nonnegative weights in \articleeq{eq:F}.
At knot numerators $p'=Gp,q'=Gq$, require
\begin{equation}\label{sup:triple}
 \max(0,p'+q'-G)\le\theta'\le\min(p',q'),\qquad
 |d'|\le64S,\qquad 0\le e'\le64S ,
\end{equation}
where $\theta'=G\theta$. Set $g=G-p'-q'+\theta'$,
$\alpha'=p'-\theta'$ and $\delta'=q'-\theta'$. These are the
numerators of $\gamma,\alpha,\delta$ on scale $G$.

\subsection{One scalar envelope}
For integer masses $0\le z\le m\le G$, let $a,b$ be upper
cost numerators on scale $GS$. With an interior reference
$l/G$ define
\begin{equation}\label{sup:env}
\begin{aligned}
 H_-&=z L_z^-+(m-z)L_{m-z}^- -m L_m^+,\\
 E_l(m,z,a,b)&=\min\big\{\max(a,b),\,
  \max(a,b+zL_l^+)+(m-z)L_{G-l}^+-H_-\big\}.
\end{aligned}
\end{equation}
Expanding $m S h(z/m)$ gives weights $z,m-z,-m$ on the three
scaled negative logarithms. Thus the upper log entry in the
last term makes $H_-$ a lower bound. By
Lemma~\artref{lem:scalar} and monotonicity in both costs,
$E_l$ bounds $GS\,\Env(m/G,z/G,a/(GS),b/(GS))$ from above.
At $m=z=0$ it returns $\max(a,b)$.

\subsection{The two inner and two outer costs}
Use the four references $l_1,\ldots,l_4$ in their recorded order.
The upper numerators of $N_1,N_2,F$ on scale $GS$ are
\begin{equation}\label{sup:outer}
\begin{aligned}
 N'_1={}&g(d'-e')-(G-p')\lambda'_1+
          E_{l_1}(G-p',g,g(K_1-d'),0),\\
 N'_2={}&-gd'-(G-q')\lambda'_2+
          E_{l_2}(G-q',g,g(K_2+d'-e'),0),\\
 F_+={}&ge'+E_{l_3}(q',\delta',\delta's'_2,N'_1)
             +E_{l_4}(p',\alpha',\alpha's'_1,N'_2).
\end{aligned}
\end{equation}
In particular, the first inner value enters the call with mass
$q'$. The value of $S B_{\rm grid}(p,q)$ in \articleeq{eq:grid} is
\begin{equation}\label{sup:readingtable}
 \mathsf W_{p'q'}=\ceil{F_+/G}
    +\left\lceil\frac{101(H_{p'}+H_{q'})}{50}\right\rceil .
\end{equation}
Here the sans serif $\mathsf W$ denotes the integer cost table.
Each entropy
uses its own mesh. Both ceilings round toward $+\infty$.
Some entries in this calculation are negative.

\subsection{Independent laws at the two means}\label{nav:readmeans}
Fix a law on the first mesh with weight numerators $u,v$
at $i/G,j/G$. Form the row
\[
 R_k=\ceil{(u \mathsf W_{ik}+v \mathsf W_{jk})/(u+v)}
\]
for all second-mesh knots $k/G$. At the required second mean,
maximize the ceiling of its weighted average over the second
list of laws. Then maximize over the first list. The resulting
integer is $S D^P_{ab}$ for the means $p_a,q_b$ in
\articleeq{eq:readint}. We have used the same first law at
every $k$, as required for an independent product. If a numerator
does not exceed the current integer maximum times its denominator,
the corresponding ceiling cannot improve the maximum.

Alternatively, write the second mean as $m/G$. Find two knots
$r/G,s/G$ with $r<s$ and $r\le m\le s$. Check that
\begin{equation}\label{sup:hull}
 (R_k-R_r)(s-r)\le (R_s-R_r)(k-r)
 \qquad\text{for every knot numerator }k .
\end{equation}
The line through $(r,R_r)$ and $(s,R_s)$ bounds the average
by its value at $m$. The law of mean $m/G$ on $r/G,s/G$ attains
this bound before the last ceiling. It is a point mass if
$m=r$ or $m=s$. Thus both methods give the same integer.

\section{Template prices on the mesh}\label{sup:templates}
Consider an $X$ step. Its conjugate uses $b_X$ and its successor
cost uses $b_Y$. For a $Y$ step exchange the two subscripts
throughout.

\subsection{Potential data}
For each base function the input specifies an integer $R_0$ and
ordinates $V_0,\ldots,V_h$. Join the points
\begin{equation}\label{sup:shape}
 \left(\frac{k R_0}{hS},\,\frac{V_k}{S}\right),\qquad 0\le k\le h,
\end{equation}
by straight segments. Here $h$ counts the segments.
Require $1\le R_0\le S$, $1\le h\le64$, $0\le V_k\le2S$ and
nonnegative, nondecreasing first differences. The domain check is
\begin{equation}\label{sup:domain}
 100(S-R_0)(G-l)\le9GS,\qquad
 l=\begin{cases}Gy_0&\text{for }b_X,\\Gx_0&\text{for }b_Y.\end{cases}
\end{equation}
Indeed $l<G$, so this is exactly $R_0/S\ge r(l/G)$ since
$R_0>0$. This gives \articleeq{eq:squaredomain} with the two
input probabilities interchanged as required there.

\subsection{Conjugate of the old potential}
For a law on the template mesh with numerator weights $u,v$ at
$i,j$, set $H=\ceil{(uH_i+vH_j)/(u+v)}$.
Monotonicity allows us to use $H/S$ as the argument of the
conjugate. On each segment the objective in
\articleeq{eq:conjugate} is affine. With the data of $b_X$,
an upper numerator on scale $S$ is therefore
\begin{equation}\label{sup:conj}
 C_*=\max_{0\le k\le h}
 \left\{\left\lceil\frac{kR_0H}{hS}\right\rceil-V_k\right\}
 =\left\lceil\frac{\max_{0\le k\le h}(kR_0H-hS V_k)}{hS}\right\rceil .
\end{equation}
The two forms agree because the ordinates $V_k$ are integers
and a ceiling commutes with a finite maximum.

\subsection{Perspective of the new potential}
Fix an atom $k/G$ of the first law. For the second law with
weights proportional to $u,v$ on $i,j$ put
\begin{equation}\label{sup:mass}
 M=\left\lceil\frac{u[G-k-i]_++v[G-k-j]_+}{u+v}\,\frac SG\right\rceil,
 \qquad Q_0=\left\lfloor\frac{9(G-k)S}{100G}\right\rfloor .
\end{equation}
These numbers round $S m_{k/G}$ upward and $S t_0(1-k/G)$
downward. If $M=0$ return $P_*=0$. For $M>0$ use the data
of $b_Y$ in
\begin{equation}\label{sup:perspective}
\begin{aligned}
 D_0&=\min\left\{hM,\left\lceil\frac{hS[M-Q_0]_+}{R_0}\right\rceil\right\},\\
 j_0&=\min\{h-1,\floor{D_0/M}\},\qquad a=D_0-j_0M,\\
 P_*&=\left\lceil\frac{(M-a)V_{j_0}+a V_{j_0+1}}{S}\right\rceil .
\end{aligned}
\end{equation}

We claim that $P_*/S$ bounds the unshifted perspective in
\articleeq{eq:perspective} at the true mass. For positive mass,
$[1-Q_0/M]_+$ bounds the true argument from above. Multiply
by $hS/R_0$ to convert to a segment coordinate. Rounding that
coordinate up to a multiple of $1/M$ and capping it at $h$
still gives an upper bound, $D_0/M$, since the true argument
lies in the domain even for mixed means. The ordinate there
is at least the true ordinate by monotonicity. It is also
nonnegative, so increasing the mass to $M/S$ preserves the
upper bound. Linear interpolation followed by a ceiling gives
the last line of \eqref{sup:perspective}. At $D_0=hM$ the last
segment is used with $a=M$. No ordinate beyond $V_h$ is needed.

The cap applies only to this numerical estimate, after the two
laws have been fixed. Lemma~\artref{lem:active} applies convexity
to \articleeq{eq:perspective} at the true masses. Capping the
argument of a perspective can destroy convexity.

At an inactive endpoint $x_i$ use instead
$M=\ceil{S(1-x_i)^2}$ and $Q_0=\floor{S t_0(1-x_i)}$.
The true argument is $r(x_i)$ for $x_i<1$, and the mass vanishes
at $x_i=1$. This supplies $J_i^X=P_*/S$ in
\articleeq{eq:inactivepolys}. Keep the shift times $(1-x)^2$
as an exact rational expression.

\subsection{Pairing the laws and applying the shifts}\label{nav:pairshift}
For each atom of $U$, use \eqref{sup:mass}--\eqref{sup:perspective}
against the law of $V$. Average the two resulting integers
$P_*$ over $U$ and take the ceiling, obtaining $P_U$. Interchange
the laws to obtain $P_V$. An upper numerator for the unshifted
active price on scale $S$ is
\begin{equation}\label{sup:score}
 Z=\ceil{(C_{*,U}+C_{*,V}+P_U+P_V)/2}.
\end{equation}
For the shift term use the ceiling $M_*$ of the average over
$U$ of the masses $M$ computed against $V$. This is the double
rounding in \articleeq{eq:twoloss}.

At means $x_i,x_j$ group all computed pairs by
$L=2048\floor{M_*/2048}$. Denote the largest $Z$ in a nonempty
group by $Z_L$. For signed integer shifts $(u,v)=(Sd_X^{kl},Sd_Y^{kl})$
at corner $kl$ set
\begin{equation}\label{sup:shift}
\begin{aligned}
 B_L(v)&=\begin{cases}L+2048&v\ge0,\\ L-2&v<0,\end{cases}\\
 F^X_{ij}(v)&=\max_{L\ {\rm occupied}}
          \{Z_L+\ceil{v B_L(v)/S}\},\\
 S A^X_{ij;kl}&=F^X_{ij}(v)-u,\qquad
 S A^Y_{ij;kl}=F^Y_{ij}(u)-v .
\end{aligned}
\end{equation}
The $Y$ calculation uses means $y_i,y_j$ and interchanges the
potentials. In both cases check $|u|,|v|\le4S$ and
$u+S b_X(0),v+S b_Y(0)\ge0$. In an $X$ step, \articleeq{eq:bucket} bounds only the successor
term $v m_*$ in the scaled shift $v m_*-u$ of
\articleeq{eq:massshift}. We subtract $u$ exactly. The retained
score and the mass endpoint need not be attained together.

The exact lifted active price and the exact common mass are
symmetric in the two laws. The mass ceilings need not be
symmetric, but an upper bound computed in either orientation
covers the same exact expression. With $a,b$ laws at the two
means, the number of tests is therefore
\[
 \tfrac12 a(a+1)+ab+\tfrac12 b(b+1)=\tfrac12(a+b)(a+b+1).
\]
Use the mixed result for both $01$ and $10$ in
\articleeq{eq:activepolys}. To reproduce the fixed calculation,
list the point mass first at each mean, then the other laws in
lexicographic order of their two support indices, lower index
first. Take $U$ to have the smaller mean or, for equal means,
to come first in this list, allowing ties. Thus \eqref{sup:mass}
averages over $V$ first, and the second ceiling follows the
average over $U$.

\subsection{Why subtract two units at a negative shift?}
A one-unit correction can fail even with the final ceiling.
On the $Y$ mesh of square \texttt{001}, use the following laws
of mean $4096/G$. The supports are in units of $1/G$.
\[
\begin{array}{c|c|c}
 &\text{Support numerators}&\text{Probabilities}\\ \hline
 U&(0,28766)&(24670,4096)/28766\\
 V&(664,8192)&(4096,3432)/7528
\end{array}
\]
Conditional on the two atoms of $U$, the true masses on scale
$S$ are $7340032$ and $437518336/941$. Their ceilings are
$7340032$ and $464951$. A second ceiling after averaging gives
\[
 M_*=L=6361088,\qquad L-S m_*=\frac{14626816}{13534403}>1.
\]
This is a $Y$ step, so the successor shift in \eqref{sup:shift}
is $u=S d_X$. Choose the test value $u=-7650$. It is admissible
because $S b_X(0)=22428$. Then
\begin{equation}\label{sup:mistake}
 \left\lceil\frac{u(L-1)}S\right\rceil=-5801
 <u m_*=-5801+\frac{487}{54137612}
 <-5800=\left\lceil\frac{u(L-2)}S\right\rceil .
\end{equation}
The mesh and shape are from the certificate. The shift is a
test value chosen to illustrate the rounding rule. The example
concerns the charge for this pair of laws, independently of
the maximum over the square.

\section{Integer ranges and array bounds}\label{sup:range}
The verification programs use unbounded integers for logarithm
series, rational polynomial operations and final comparisons.
The faster versions use signed 64-bit integers for the two
mesh calculations. We bound intermediate products before any
tests on the resulting entries. The programs require 64-bit
indices as well, since an array of indices is multiplied by a
signed shift in one implementation. The fixed calculation can
also run entirely with unbounded integers.

\subsection{Reading calculation}
The log numerators are at most $16S$. Thus
\eqref{sup:hpm}--\eqref{sup:raise} use products at most $16GS$.
The log intervals have width one at positive arguments.
Consequently $h_k^+\le S+2$ and $H_k\le18S$. Each numerator
from \eqref{sup:length} is at most $40S$.

The inputs to the mixed slopes have magnitude at most $24S$,
giving at most $2400S$ before division by 100 and $24S$ after
the ceiling. An adjusted slope in \eqref{sup:outer} has magnitude
at most $152S$. In units of $GS$, the three terms in $H_-$
have total absolute value at most 48. Either inner call has
an affine bound of magnitude at most $152+16+16+48=232$.
Including the linear terms gives at most $232+128+24=384$ for
either inner price. Each outer call uses at most
$384+16+16+48=464$, so the two together with $ge'$ use at
most $992$. These estimates cover the operations before the
minimum in \eqref{sup:env}, including the regrouping of its
logarithm terms.

A sharper bound explains the check on the completed table.
We have
\[
 b\le E_l(m,z,a,b)\le\max(a,b)
\]
since $zL_l^++(m-z)L_{G-l}^+\ge H_-$ by cross entropy.
In \eqref{sup:outer} the inner calls thus return nonnegative
values, and
\begin{align*}
 N'_1&\le g\{\max(K_1,d')-e'\}-(G-p')\lambda'_1\le88GS,\\
 N'_2&\le g\max(-d',K_2-e')-(G-q')\lambda'_2\le88GS .
\end{align*}
The outer calls return at least $N'_1,N'_2$ and at most $88GS$
each. The terms in $d',e'$ outside the inner calls cancel in
$ge'+N'_1+N'_2$. Hence $-48GS\le F_+\le240GS$.
Since $101(H_{p'}+H_{q'})\le3636S$,
\begin{equation}\label{sup:Wsize}
 -48S\le \mathsf W_{p'q'}\le313S .
\end{equation}
Even the looser check $|\mathsf W_{p'q'}|<512S$ bounds the two weighted
numerators by $512GS$ each. The products in \eqref{sup:hull}
and the initial maximum $-1024S$ times a denominator are bounded
in magnitude by $1024GS$. Thus $2048GS=2^{49}$ suffices for the
reading operations, including signed ceilings and negations.

\subsection{Template calculation}
Shape checks use differences of magnitude at most $4S$ and
products at most $100GS$ in \eqref{sup:domain}. The numerator
of the raised entropy average is at most $18GS$. In
\eqref{sup:conj} the two products in a difference are at most
$18\cdot64 S^2$ and $2\cdot64 S^2$. In \eqref{sup:mass} the
first numerator after multiplication by $S/G$ is at most $GS$,
and the threshold numerator at most $9GS$. The unreduced
inactive square contributes at most $G^2 S=2^{53}$. The
uncapped product in \eqref{sup:perspective} is at most
$64S^2$, and the interpolation numerator at most $2S^2$
since its two weights sum to $M\le S$.

The zero knot and $H\le18S$ give $-2S\le C_*\le18S$.
Thus the initial maximum $-8S$ is low enough. Each perspective
numerator after its ceiling is between 0 and $2S$. The next
weighted numerator is at most $2GS$, and $-2S\le Z\le20S$.
Empty groups are marked by $-128S$. Since $0\le M_*\le S$,
the group index runs from $0$ through $4096$, including both
ends. Only the signed product uses a mass bound as small as
$-2$ or as large as $S+2048$. Its magnitude is at most
$4S(S+2048)$, including trial shifts, which are checked before
multiplication. All these operations fit within
$21\cdot64 S^2<2^{57}$, allowing for ceiling additions.

A mesh with $N$ knots has $1+a(N-1-a)$ laws at the knot of
index $a$, starting with index zero. For $N\le1027$ this is
at most $263170$. The total number of pairs over the two
directions and $396$ squares is below $2^{47}$ even with this
worst-case count. In the fixed calculation a row for a template
law stores one conjugate and two entries for each knot of the
opposing law's mesh. Both laws use the same mesh, so indices
$2k+1,2k+2$ are at most $2N$ in a row of length $2N+1$.
All denominators in the two-atom averages are positive, and
zero masses are handled before division.

\section{A worked square}\label{sup:corner}
Each digit in \texttt{12202} gives one binary digit per axis,
with $x$ first. The binary strings $01101$ and $10000$ select
\[
 [13/32,14/32]\times[16/32,17/32]
 =\frac1G\big([13312,14336]\times[16384,17408]\big).
\]
The gaps in \eqref{sup:gaps} have numerator pairs
$(6240,7168)$ and $(9216,10336)$. Both reading meshes have
52 knots and both template meshes have 42.

\subsection{From a knot to a reading price}
The prices in \articleeq{eq:prices} have the following numerators.
\[
\begin{array}{crrrr}
 j & S s_j & S B_j & S A_j & S\lambda_j\\ \hline
 1 & 32312259 & 11620353 & -10484697 & 5517976\\
 2 & 18190155 & 2376157 & -21658947 & -4116604
\end{array}
\]
For the triples $(s_j,B_j,A_j)$, the upper numerators in
\eqref{sup:length} are, in order of increasing $j$,
\[
 (812602,3922883,14732644),\qquad
 (2430897,7258940,23528327).
\]

Take $p'=6240$, $q'=10336$. The chosen triple
$(\theta',d',e')=(6142,4339757,0)$ gives
$g=22334$, $\alpha'=98$ and $\delta'=4194$.
The two rounded slopes are $5651990$ and $-4113321$.
The four references in \eqref{sup:outer} have numerators
$(27588,32161,2752,295)$. Formula \eqref{sup:env} gives
inner values $48328,2160516920$, so
\[
 N'_1=-49456686162,\qquad N'_2=-2419954990 .
\]
The two outer values are $-1659705104,-2264263608$, in that
order, and $F_+=-3923968712$. The raised ordinates are
$5899367$ and $7552679$. Hence
\begin{equation}\label{sup:node}
 \mathsf W_{6240,10336}=-119750+27173133=27053383 .
\end{equation}

This entry alone does not give the price at the two means.
For $(p_0,q_1)$ there are $541\cdot609$ pairs of laws.
A maximizing first law has masses $(8091,1799)/9890$ on
$(4441,14331)/G$. The second is the point mass at $10336/G$.
The two entries at this column are $25790412$ and $33078071$.
The first ceiling gives
\[
 \left\lceil\frac{8091\cdot25790412+1799\cdot33078071}{9890}
 \right\rceil=27116044 .
\]
The point mass leaves this integer unchanged. Maximizing in
all four cases gives the following reading prices. The second
array gives the corner shifts, with $x$ indexing the rows.
\begin{equation}\label{sup:arrays}
 S(D^P_{ij})=
 \begin{pmatrix}26242564&27116044\\27037477&27799861\end{pmatrix},
 \qquad
 S(d_X^{kl},d_Y^{kl})_{kl}=
 \begin{pmatrix}(36120,16597)&(26288,76256)\\
                 (33179,16666)&(32282,74940)\end{pmatrix}.
\end{equation}

\subsection{The two template prices}
On the $X$ mesh there are 415 laws at the lower endpoint and
419 at the upper. The $Y$ mesh gives 421 at each. The unshifted inactive values are
\[
 S(J^X_0,J^X_1)=(2056594,1823471),\qquad
 S(J^Y_0,J^Y_1)=(1374408,1187372).
\]
For the shifted active values $S A^X_{ij;kl},S A^Y_{ij;kl}$
in \eqref{sup:shift}, put $ij=00,01,11$ down the rows and
$kl=00,01,10,11$ across the columns. The arrays are
\begin{equation}\label{sup:active}
\begin{aligned}
 S(A^X_{ij;kl})&=\begin{pmatrix}
 2062444&2083477&2065398&2077236\\
 1939721&1968561&1942684&1962148\\
 1825782&1853572&1828743&1847182
 \end{pmatrix},\\
 S(A^Y_{ij;kl})&=\begin{pmatrix}
 1383438&1321549&1382702&1324224\\
 1286442&1224709&1285752&1227289\\
 1252809&1193148&1252740&1194465
 \end{pmatrix}.
\end{aligned}
\end{equation}

At control $(0,3)$ the physical corner is $01$ and the mean
indices are $00$ for $X$ and $11$ for $Y$. Read column two of
\eqref{sup:active}, using row one for $X$ and row three for $Y$.
In each case two point masses at the prescribed mean give the
largest rounded score after the shifts. Here is the calculation.
For these choices $C_{*,U}=C_{*,V}$, $P_U=P_V$, and $M_*=L$.
The correction column gives the ceiling in \eqref{sup:shift}.
\[
\begin{array}{c|r|r|r|r|r|r|r}
\text{Step}&32U=32V&C_{*,U}&P_U&L&Z&\text{Correction}&S A\\ \hline
 X&13&1210524&884924&1572864&2095448&14317&2083477\\
 Y&17&1269397&0&0&1269397&7&1193148
\end{array}
\]
Add the correction to $Z$ and subtract $26288$ in the first
row and $76256$ in the second. The $Y$ step has zero mass,
but its group still uses $L+2048$. This accounts for the charge
$\ceil{26288\cdot2048/S}=7$. These tests attain the two entries.
The full lists of $86320$ and $88831$ unordered pairs of laws,
respectively, establish maximality.

On scale $S$ the two inactive values are
\[
 2056594+(19/32)^2\,76256,\qquad
 1187372+(15/32)^2\,26288 .
\]
Both exceed their active values, $2083477$ and $1193148$.
Using $N_*=102400S$, substitution in \articleeq{eq:C} gives
$N_* C^\uparrow=822301988373$. At means $p_0,q_1$ the reading numerator is
\[
 N_*[P_{\rm read}]_{03}=822301988373+102400\cdot27116044=3598984893973 .
\]
Hence
\begin{equation}\label{sup:cornercontrol}
 \Gamma_{03}
 =\frac{3598984893973+(7/4)(213348067200+122178372800)}
       {(369/80)N_*}
 =\frac{34033789951}{32212254720}.
\end{equation}

\subsection{Two comparisons on the same square}
At $(a,b)=(1,1)$ take $i_1i_2i_3$ as rows and $j_1j_2j_3$ as
columns, both ordered $001,010,100$. Subtract the inactive $X$
value in \articleeq{eq:tupleX} from the active one and multiply by $N_*$ to get
\[
 \begin{pmatrix}
 299887000&299887000&-591593200\\
 -599515000&-599515000&313363200\\
 -599515000&-599515000&313363200
 \end{pmatrix}.
\]
The average difference is negative, and the $Y$ difference is negative for
all nine tuples. By \articleeq{eq:controls} the correct control
is $\Gamma_{11}=17033067459481/16157968957440$. Allowing the
branch to change within the group adds the four positive
differences with their weights, an increase of
\begin{equation}\label{sup:premature}
 \frac{7/4}{369/80}\,
 \frac{2(299887000+313363200)}{9N_*}
 =\frac{107318785}{1782948298752}.
\end{equation}

At $(a,b)=(0,2)$ even the test against $1.05655$ changes
outcome. Here $i_1i_2i_3=000$. From \articleeq{eq:tupleX} and
\articleeq{eq:tupleY} the differences on the same scale are
\[
\begin{array}{c|rrr}
 j_1j_2j_3&011&101&110\\ \hline
 X&-111700&-22400&-22400\\
 Y&-6383846400&-6383846400&5888048800
\end{array}
\]
Both means are negative. Allowing the branch to vary within
the group adds just the positive entry with its weight, giving
\[
 \Gamma_{02}+\frac{7/4}{369/80}\frac{5888048800}{3N_*}
 =\frac{509938629191171}{482584672862208}>1.05655 .
\]
Thus the test on the largest control would fail. The increase
alone would say nothing about whether the polynomial exceeds
the threshold at any point.

Finally the reading value at the upper right corner on scale
$N_*$ is $105088443029158/29$. At the lower left the two
template maxima on this scale are $211194377300$ and
$141664051200$. Using them together gives
\articleeq{eq:loss}. These two corners cannot describe a
single pair of input probabilities. This comparison concerns
the five polynomials of this record.

\section{Verification and cross-checks}\label{sup:checks}
The article uses the fixed choices as the certificate. The two
other calculations use the square records to generate choices
again. All three evaluate \articleeq{eq:controls} for the same
five polynomials in the order
\[
 P_{\rm read},\quad P_{X,\mathrm o},\quad P_{X,\mathrm a},
 \quad P_{Y,\mathrm o},\quad P_{Y,\mathrm a}.
\]
The verification package (reserved Zenodo DOI
\mbox{\href{https://doi.org/10.5281/zenodo.25625744}{10.5281/zenodo.25625744}}) contains
the input records, code and instructions for all three calculations.

\subsection{The fixed calculation}
Read the addresses and check the cover as in
Proposition~\artref{prop:certificate}. The numbers of squares
at depths two through eight, before reflection, are
\[
 1,\quad16,\quad40,\quad61,\quad105,\quad161,\quad12 .
\]
Match each address to one record of discrete choices. Use
Sections~\ref{sup:data}--\ref{sup:templates} to construct the
reading table, inactive endpoints and active prices with shifts.
Evaluate the five polynomials with exact rational arithmetic
by \articleeq{eq:bread}, \articleeq{eq:activepolys} and
\articleeq{eq:inactivepolys}.

For a univariate cubic with values $v_i$ at $i/3$, put
$p=27v_1-8v_0-v_3$ and $q=27v_2-v_0-8v_3$.
The two middle Bernstein coefficients $b_1,b_2$ satisfy
$12b_1+6b_2=p$ and $6b_1+12b_2=q$. Thus the coefficient
vector is
\begin{equation}\label{sup:recover}
 (v_0,(2p-q)/18,(2q-p)/18,v_3).
\end{equation}
Apply this operation in $w$ and then in $t$ to obtain each
four by four array. Entry $4a+b$ of a flattened array is
the coefficient at $(a,b)$, with indices starting at zero.

\subsection{Two calculations from the square records}
One program traverses the dyadic tree from the root. On
subdivision it keeps every child whose lower $x$ endpoint
is at most its lower $y$ endpoint. In a diagonal square,
the omitted child meets the upper triangle only at the center,
which belongs to retained children. In any retained square
off the diagonal all four children remain. The traversal
checks that it reaches each recorded leaf exactly once.
This program enumerates the two lists of reading laws and
groups the 64 tuples in
\articleeq{eq:tupleR}--\articleeq{eq:tupleY} by counts.

The other program checks $x_0\le y_0$ for each square and
excludes duplicate addresses and strict prefixes. Thus the
original dyadic squares have disjoint interiors. Reflect each
square with $x_0<y_0$ across the diagonal and add its image.
The new interiors lie below the diagonal and miss the diagonal
squares, which are invariant under reflection. The total area
in units of $G^{-2}$ is $G^2$. Any point outside this finite
closed union would have a relative neighborhood of positive
area outside it, proving coverage by contradiction. The program checks the supporting lines in
\eqref{sup:hull} and expands the five polynomials in powers of
$t,w$. It converts each monomial to Bernstein form using
\begin{equation}\label{sup:power}
 t^k=\sum_{a=k}^3\frac{\binom ak}{\binom3k}\, B_a(t),
 \qquad 0\le k\le3,
\end{equation}
and the same formula in $w$. This identity follows by factoring
out $t^k$ and applying the binomial theorem to the remaining
sum.

Both calculations also enclose logarithms in a different way
from \eqref{sup:logrec}. For $1\le v\le2$ and $z=(v-1)/(v+1)$,
put
\[
 A^-=\sum_{j=0}^{m-1}
  \left\lfloor\frac{2^{b+1}z^{2j+1}}{2j+1}\right\rfloor,\qquad
 A^-\le 2^b\ln v\le A^-+m+\ceil{2^b E_m(z)}
\]
by \articleeq{eq:short}. The tuple calculation writes
$G/k=2^a v$, takes $(b,m)=(60,16)$ and uses $9/8$ for the
upper bound on $1/(1-z^2)$. The power calculation writes
$k=2^j v$ and takes $(b,m)=(80,24)$ with the uniform tail
at $z=1/3$. Divide the intervals for $\ln v$ by the positive
interval for $\ln 2$, rounding outward on scale $S$. Add
$aS$ in the first case or subtract the interval from
$(15-j)S$ in the second. At powers of two use the convention
of \eqref{sup:logs}. The resulting integer intervals agree for
all $32768$ positive arguments.

\subsection{What the calculations share}
The numerical search sought a cover on which every normalized
control was at most $1.05655$. The three weights in
\articleeq{eq:weights} were fixed throughout the construction
of the cover. At a square's center, the search adjusted the
eight reading prices against the most expensive pairs of laws
on a trial grid. A separate linear program fitted potential
ordinates by imposing convexity, monotonicity and constraints
from a finite list of active tests. The domains were then
extended to cover the square, and the rounded slopes made
nonnegative and nondecreasing. If the integer test missed the
target, subdivision allowed a new fit on each smaller square.
The search used finer meshes at greater depths.

The verification package starts with the resulting records.
It requires neither the search programs nor any optimality
assumption. The two additional calculations use floating point
to generate meshes and references separately and share one routine
for proposing $(\theta,d,e)$. They round and restrict the
triple to \eqref{sup:triple} and compute the actual cost by
integer bounds. In both calculations the shifts are chosen
to bring the two branches close at each corner. At corner
$kl$, start at $v=0$ and repeat these assignments in order
ten times, with $\operatorname{trunc}$ denoting rounding
toward zero,
\begin{equation}\label{sup:proposal}
\begin{aligned}
 u&\gets F^X_{kk}(v)-
  \operatorname{trunc}\{S J^X_k+(1-x_k)^2 v\},\\
 v&\gets F^Y_{ll}(u)-
  \operatorname{trunc}\{S J^Y_l+(1-y_l)^2 u\}.
\end{aligned}
\end{equation}
Raise $u,v$ if necessary to satisfy \articleeq{eq:shift} and
check their ranges. Both calculations checked that none of the $3168$
components needed a final increase.
The truncations serve only to propose shifts. All prices are
then bounded by \eqref{sup:shift} and the exact inactive shift
terms, regardless of convergence.

The fixed choices were exported from the tuple calculation.
The fixed route verifies the choices without invoking the
proposal procedure. At a common template mean, both additional
routes put the point mass first and order the two-knot laws
by upper index, then lower index. This can change the group
of a rounded mass in \eqref{sup:shift}. We compare the resulting
polynomial coefficients and controls after applying the shifts.
The three routes share the analytic
reduction and the square records. In the compiled versions
they also share the numerical libraries. Agreement checks
the implementation of the finite tests. The arguments in
Sections~\artref{sec:finite} and \artref{sec:polynomials} of
the article justify their extension to the continuum.

\subsection{Checking the result}
For each square write $r$ for the recorded integer. The leaf
test used with the search threshold is
\[
 \ceil{\Delta\max_{a,b}\Gamma_{ab}}\le r\le1056550000000 .
\]
For exact reproduction we check equality on the left and compare
the fractions themselves. Across the cover the three calculations
agree on the four reading prices and four shift pairs per square,
all $396\cdot5\cdot16=31680$ polynomial coefficients and all
$6336$ controls. Comparing the recomputed controls with the
reference table is a separate test. The maximum and its rounding
are \articleeq{eq:exact} and \articleeq{eq:roundrho}.

The package checks the powers in \articleeq{eq:strict} and the
smaller rational comparison \articleeq{eq:small}. As an additional
check on the printed decimal, enclose $\log u$ as
$1+\ln(u/2)/\ln2$ using \articleeq{eq:short} with ten terms
at $(u-2)/(u+2)$ and 24 terms at $1/3$. The upper logarithm
bound at the left endpoint below is less than $\rho$, and the
lower bound at the right endpoint is greater. This gives
\[
 2.07994862786124196649<2^\rho<2.07994862786124196650 .
\]

\par\noindent\begin{minipage}{\linewidth}
Run the following commands from the extracted package directory
with assertions enabled. Only the first three recompute prices
on all $396$ squares. The last three reprice selected squares
and use the supplied controls to check the global maximum.
The first two need NumPy and Numba. The others require only
the Python standard library.
\begin{center}
\begin{tabular}{@{}ll@{}}
\toprule
Command & Scope\\
\midrule
\texttt{python -B verify.py} & Full fixed calculation\\
\texttt{python -B verify.py -{}-all} & All three calculations and examples\\
\texttt{python -B -S verify.py -{}-plain} & Full fixed calculation with unbounded integers\\
\midrule
\texttt{python -B -S verify.py -{}-quick} & Recompute prices on four squares\\
\texttt{python -B -S verify.py -{}-examples} & Examples in III--IV, S1, S2, S4, S6 and S8\\
\texttt{python -B -S verify.py -{}-leaf 12202} & All 16 rows on the worked square\\
\bottomrule
\end{tabular}
\end{center}
The package guide lists dependencies, timings, expected results
and rejection tests.
\end{minipage}\par

\section{A comparison with two-way transport}\label{sup:transport}
The two-way transport inequality \cite[Th.~7.2, eq.~(24)]{Transport}
allows two word laws on each family. In that inequality,
the bars average each word entropy and each projection residual
over the two product laws. Suppose the two laws on $\X$ coincide,
and likewise on $\Y$. The common law on $\X$ may differ from the
one on $\Y$. Then $\bar c_X,\bar c_Y$ become $H(X),H(Y)$, and
$\bar s_X,\bar s_Y$ become $\Delta_X,\Delta_Y$ of
\articleeq{eq:projections}. We first identify the resulting local
price within Theorem~\artref{thm:templates}. We then
compare that price with the one used at a corner of square
\texttt{12202}.

\subsection{The transport price for matching laws}
Fix $0\le t\le1$ and $\lambda\ge0$ for all coordinates. At any
one coordinate put
\[
 a=\frac{1}{1+2\lambda},\quad
 \zeta=1-a,\quad t_0=at .
\]
Use $R_X=R_Y=1$ and the two functions
\begin{equation}\label{sup:hinge}
 b_X(z)=h(x)[z-\zeta]_+,\qquad b_Y(z)=h(y)[z-\zeta]_+ .
\end{equation}
On $0\le g\le h(x)$ we have $b_X^*(g)=\zeta g$, since the
breakpoint is a maximizer in \articleeq{eq:conjugate}.
The two entropy arguments of this conjugate lie in that
interval by concavity of $h$. This calculation precedes all
mesh approximations.

Take independent, finitely supported biases $U,V$ of mean $x$
in $[0,1]$. Write
\[
 k(u,v)=(1-u)(1-v)-m(u,v)=\min\{uv,(1-u)(1-v)\}.
\]
The following quantities give the specialization of the local
prices in the two-way transport theorem \cite[Th.~7.2]{Transport}. The subscript names the family being coupled.
\begin{equation}\label{sup:transportdata}
\begin{aligned}
 C_X&=(1-x)^2,\qquad D_X^0=h(y)(1-x)[1-x-t]_+,\qquad
 \bar k_X=\E k(U,V),\\
 L_X&=\E_U\min\{(1-U)[1-x-t]_+,\E_V k(U,V)\},\\
 g_X&=\lambda\E[h(U)+h(V)]-\tfrac12 h(y)(L_X+L'_X).
\end{aligned}
\end{equation}
Here $L'_X$ exchanges $U,V$ in $L_X$. Define the $Y$ quantities
by exchanging $x,y$ and using biases of mean $y$.

For $z\ge0$ put $F_X(z)=\sup_{U,V}\{g_X-z\bar k_X\}$ over the
indicated laws, and define $F_Y$ analogously. Let
\begin{equation}\label{sup:fixed}
 B_X=F_X(B_Y),\qquad B_Y=F_Y(B_X).
\end{equation}
The functions take values in $[0,2\lambda]$. Indeed, biases
supported on $\{0,1\}$ give zero, and $h\le1$ bounds the positive
terms. Since $0\le\bar k_X\le\min\{x^2,(1-x)^2\}\le1/4$ and the
same holds for $\bar k_Y$, both functions are $1/4$-Lipschitz.
The map on $[0,2\lambda]^2$ is a contraction in the maximum
norm, hence has a unique fixed point. The earlier local price is
\[
 \Psi=\tfrac12(D_X^0+D_Y^0+C_XB_Y+C_YB_X).
\]

To identify this expression in the present bound, note that
$m_U=(1-U)(1-x)-\E_V k(U,V)$. With the factor from
\articleeq{eq:factors},
\[
 m_U b_Y(z_U)=a h(y)[m_U-t(1-U)]_+ .
\]
This also holds if $m_U=0$. The identity
$[r-s]_+=[r]_+-\min\{[r]_+,s\}$ for $s\ge0$, applied with
$r=(1-U)(1-x-t)$ and $s=\E_V k(U,V)$, gives the expectation
on the right as $a(D_X^0-h(y)L_X)$. The reverse
term uses $L'_X$. Since $\E m(U,V)=C_X-\bar k_X$ and
$\zeta=2a\lambda$, \articleeq{eq:inactiveprice} and
\articleeq{eq:activeprice} now give
\begin{equation}\label{sup:decompose}
 J_X=aD_X^0+C_X d_Y,\qquad A_X-J_X=ag_X-d_Y\bar k_X-d_X .
\end{equation}
Take $d_X=a B_X$ and $d_Y=a B_Y$. These shifts are nonnegative.
By \eqref{sup:fixed} the supremum of $A_X-J_X$ is zero, as is
that of $A_Y-J_Y$. Thus
\begin{equation}\label{sup:matching}
 T_X+T_Y=J_X+J_Y=2a\Psi .
\end{equation}
Multiplying \articleeq{eq:template} by $1/(2a)$ now bounds
$(1+2\lambda)(\Delta_X+\Delta_Y)/2$ by
$t\{H(X)+H(Y)\}/2+\sum_i\Psi_i$. This recovers the stated
transport inequality with matching laws. The original theorem also
allows different laws on each family.

\subsection{A strict comparison at the determining corner}\label{nav:strictcorner}
Fix $(x,y)=(13/32,17/32)$ and $t_0=9/100$. In \eqref{sup:hinge}
keep the slopes $h(x),h(y)$ but allow \emph{separate} breakpoints
$\zeta_X,\zeta_Y$ anywhere in $[0,1]$. Allow all domain lengths
and shifts satisfying \articleeq{eq:domain} and
\articleeq{eq:shift}. This includes all the choices in the
preceding subsection with $at=t_0$. We claim that
\begin{equation}\label{sup:restricted}
 T_X+T_Y>0.39109
\end{equation}
throughout this larger class.

First put $\xi_X=\min\{\zeta_X,r_Y\}$ and
$\xi_Y=\min\{\zeta_Y,r_X\}$, where
$r_Y=101/125$ and $r_X=403/475$. In evaluating $b_X$ on a
successor, its argument never exceeds $r_Y$, so replacing
$\zeta_X$ by $\xi_X$ leaves those values unchanged. In the
conjugate use the test point $\xi_X\le R_X$, where $b_X$ vanishes.
This gives $b_X^*(g)\ge\xi_X g$. The same argument applies to
$b_Y$.

To bound the suprema in \articleeq{eq:pricesT} from below, use
these independent test laws. In each row $U$ is constant and $V$
has the same mean as $U$.
\[
\begin{array}{c|c|c|c|c}
 \text{Step}&32U&32V&\text{Probabilities for }V&\E m(U,V)\\ \hline
 X&13&11,25&6/7,1/7&3/14\\
 Y&17&12,18&1/6,5/6&1/64
\end{array}
\]
Write $h_j=h(j/32)$ and let $\eta_X,\eta_Y$ be the averages
of the two expected entropies in the respective rows,
\[
 \eta_X=\tfrac12(h_{13}+\tfrac67 h_{11}+\tfrac17 h_{25}),\qquad
 \eta_Y=\tfrac12(h_{17}+\tfrac16 h_{12}+\tfrac56 h_{18}).
\]
In an $X$ step the unshifted successor term for $U$ is
\[
 m_U b_Y(z_U)=h_{17}[(1-\xi_Y)m_U-t_0(1-U)]_+ .
\]
The expression for $V$ is the same with $V$ in place of $U$.
Discard atoms with zero conditional mass, which contribute zero.
Here $m_U>0$, and $m_V>0$ only for $V=11/32$. Replacing each
positive part by its argument on these atoms gives a lower
bound with coefficient
$\tfrac12(19/32+\tfrac67\cdot21/32)=37/64$ on the subtracted
threshold $t_0$. The unshifted sum is also nonnegative, so we
can take the positive part \emph{after} averaging.
In a $Y$ step use just nonnegativity of the unshifted terms.
Including the shifts, the four tests give
\begin{equation}\label{sup:fourtests}
\begin{aligned}
 J_X&=h_{17} C_X(r_X-\xi_Y)+C_X d_Y,\\
 J_Y&=h_{13} C_Y(r_Y-\xi_X)+C_Y d_X,\\
 A_X&\ge \xi_X\eta_X
 +h_{17}\big[(1-\xi_Y)\tfrac{3}{14}-t_0\tfrac{37}{64}\big]_+
 +\tfrac{3}{14}d_Y-d_X,\\
 A_Y&\ge \xi_Y\eta_Y+\tfrac{1}{64}d_X-d_Y .
\end{aligned}
\end{equation}
To eliminate the shifts use
\[
 T_X+T_Y\ \ge\ (1-u)J_X+uA_X+(1-v)J_Y+vA_Y .
\]
The cancellation equations in \cite[Lemma~9.2]{Transport}
for the two test laws above are
$u=(1-v)C_Y+v/64$ and $v=(1-u)C_X+3u/14$, giving
\[
 u=\frac{1084657}{7132913},\qquad v=\frac{2364673}{7132913}.
\]
Both lie in $[0,1]$. Substitution of \eqref{sup:fourtests} leaves
only nonnegative coefficients on the entropies. The resulting
lower bound is affine on each of two rectangles, separated
by the line $\xi_Y=2423/3200$ where the positive part changes
slope. It suffices to check the six points in
\[
 \{0,r_Y\}\times\{0,2423/3200,r_X\}.
\]

For $j=11,12,13,17,18,25$ take
$q_j=9283,9544,9744,9971,9886,7578$, respectively. The lower
bounds $q_j/10^4<h_j$ follow by the integer comparisons
\[
 2^{32q_j}\big[j^j(32-j)^{32-j}\big]^{10000}<32^{320000}.
\]
Using these six rational bounds, the smallest of the six
values occurs at $(r_Y,2423/3200)$ and equals
\[
 \frac{892690121709747}{2282532160000000}>0.39109 .
\]
This proves \eqref{sup:restricted}.

Table~\artref{tab:corner} of the article gives
\begin{equation}\label{sup:cornerprice}
 T_X+T_Y\le\frac{213348067200+122178372800}{102400 S}
 =\frac{209704025}{536870912}<0.39061
\end{equation}
for the certified functions. If we use the reading polynomial
from the same table, the one-breakpoint functions satisfy
\[
\begin{aligned}
 \frac{P_{\rm read}(0,1)+(7/4)(T_X+T_Y)}{369/80}
 &>\frac{3598984893973/(102400S)+(7/4)\,0.39109}{369/80}\\
 &=\frac{174453602495851}{165087805440000}>1.05670 .
\end{aligned}
\]

\subsection{Effect of rounding the reading price}\label{nav:roundprice}
We now bound the reading price $\Read(x,y)$ in
\articleeq{eq:reading} from below. We retain the integer knot
table \eqref{sup:readingtable} and interpolate it as before.
We omit the two ceilings on successive averages in
Section~\ref{sup:read}-C and use the exact code cost $C$ in
place of the upper bound $C^\uparrow$ in Table~\artref{tab:corner}.

For each of the six prices $s$, use its reference probability
$l/G$ in the variational inequality
$L(s)\ge h(l/G)-s\,l/G$ from \articleeq{eq:code}. Thus
\[
 S L(s)\ge\frac{l L_l^-+(G-l)L_{G-l}^- - l S s}{G}.
\]
The reference numerators in the order of \articleeq{eq:prices}
are $(2122,9072,23068,5963,14781,28078)$. Using \eqref{sup:logs}
and \articleeq{eq:C} gives
\[
 S C(x,y)\ge \frac{13470516708320511}{1677721600}.
\]
In the supremum take the two laws used just after
\eqref{sup:node}. They have the required means and use only
knots, so their expectation of the interpolant on scale $S$
is exactly $268177673221/9890$. Adding
these two bounds and dividing by $S$ gives $\Read(x,y)>4.189622$.
Combining this with \eqref{sup:restricted} gives
\[
 \frac{\Read(x,y)+(7/4)(T_X+T_Y)}{369/80}>
 \frac{4.189622+(7/4)\,0.39109}{369/80}
 =1.05670+\frac{1}{6150000} .
\]
The comparison fixes the two slopes in \eqref{sup:hinge}
and uses the eight prices in \articleeq{eq:prices} and the
interpolated cost table of \texttt{12202} at one point. Each
of the two comparison functions has one breakpoint, and their
locations may differ. Changing the reading data at this point
can change the combined price. The calculation does not compare
other slopes or the full system of weighted input laws in
\cite{Transport}. It gives no lower bound on achievable rates.

\end{document}